\documentclass[11pt]{article}

\usepackage[a4paper,margin=2.5cm]{geometry}
\usepackage{amsmath,amssymb,amsthm,mathtools}
\usepackage[dvipsnames]{xcolor}
\usepackage{enumitem}
\usepackage{booktabs,tabularx}
\usepackage{tikz}
\usepackage[colorlinks=true,linkcolor=black,citecolor=black,urlcolor=black]{hyperref}

\numberwithin{equation}{section}
\theoremstyle{plain}
\newtheorem{theorem}{Theorem}[section]
\newtheorem{lemma}[theorem]{Lemma}
\newtheorem{proposition}[theorem]{Proposition}
\newtheorem{corollary}[theorem]{Corollary}
\theoremstyle{definition}
\newtheorem{definition}[theorem]{Definition}
\newtheorem{example}[theorem]{Example}
\newtheorem{remark}[theorem]{Remark}
\newtheorem{question}[theorem]{Question}

\newcommand{\B}{\mathcal{B}}
\newcommand{\M}{\mathcal{M}}
\newcommand{\N}{\mathcal{N}}
\newcommand{\Sc}{\mathcal{S}}
\newcommand{\R}{\mathcal{R}}
\newcommand{\D}{\mathcal{D}}
\newcommand{\A}{\mathcal{A}}
\newcommand{\vt}{\mathbin{\bar{\otimes}}}
\newcommand{\sconv}{\xrightarrow{\ \mathrm{s}\ }}
\newcommand{\Sbar}{\bar{S}}
\newcommand{\C}{\mathbb{C}}

\title{Network nonlocality across spacetime regions: strong stability, quantized Bell values, and vacuum clustering}

\author{Shuyuan Yang$^{1,2,3}$ \thanks{\texttt{yangshuyuan2000@163.com}},
Jinchuan Hou$^{4}$\thanks{\texttt{jinchuanhou@aliyun.com}},
Kan He$^{5}$ \thanks{\texttt{hekanquantum@163.com}}
\\[5pt]
\small $^1$School of Mathematics, North University of China, Taiyuan 030051, China\\
\small $^2$School of Cyberspace Science and Technology, Beijing Institute of Technology, Beijing 100081, China\\
\small $^3$Center for Quantum Technologies, National University of Singapore, Singapore 117543, Singapore\\
\small $^4$College of Mathematics, Taiyuan University of Technology, Taiyuan, 030024, China\\
\small $^5$School of Mathematics and Statistics, Shaanxi Normal University, Xi'an, 710119, China
}

\date{}

\begin{document}
\maketitle

\begin{abstract}
We study how the geometry of spacetime regions and the structure of local algebras control the violation of network Bell inequalities. Quantum networks are described by commuting von Neumann algebras at three levels: an independence-constrained model (IC-CAM), a source-supported model (SS-CAM), and a full complementary-port model (FCP-CAM). In the standard FCP-CAM, maximal violation is equivalent to strong stability of the source factors, on all normal states for entanglement swapping and on all normal source-product states for stars. For general networks we prove a blockwise equivalence for aggregate measurements in the standard FCP-CAM and bounds in the SS-CAM and IC-CAM, and we describe the range of optimized values over normal states. We then realize the three models by massive free scalar fields. Complementary wedges give a standard FCP-CAM, and every normal compatible state attains the value $\sqrt2$ on every network graph. Regions at a positive distance give an SS-CAM. There we prove that the product vacuum of a star with $h$ sources has value at most $\sqrt{1+e^{-2\kappa/h}}$, where $\kappa$ is the smallest product of mass and distance, although all leaf algebras remain strongly stable. If $r$ sources have complementary wedges and the others have strictly separated double cones, the values on normal source-product states fill exactly the interval $[2^{r/(2h)},\sqrt2]$. Violation is nevertheless generic at every distance. The decay estimate follows from a general IC-CAM bound $\sqrt{1+\rho^{2/h}}$ in terms of a maximal correlation coefficient $\rho$.
\end{abstract}

\noindent\textbf{Keywords:} network nonlocality; local algebras; strong stability; split property; vacuum clustering; maximal correlation.

\section{Introduction}

Bell nonlocality, beyond classical local models, has been verified theoretically and experimentally \cite{Bell,CHSH}. 
In quantum field theory (QFT), quantum observable algebras adopts mutually commuting algebras of observables, replacing a prescribed tensor decomposition into parties. The algebraic framework is from Haag and Kastler \cite{HK} and local observable algebras are analyzed by Kadison and Araki \cite{Kadison,Araki1,Araki2}, who  make the representation and type of a local algebra of the physical description. Here commuting observables expresses the compatibility of quantum operations at different parties. 

Summers and Werner first studied bipartite Bell inequalities for commuting von Neumann algebras, developed the algebraic Bell framework and established vacuum entanglement in the QFT settings \cite{SW1,SW2}. Their subsequent structural theorems \cite{SW3} distinguish maximal violation in every vector state, which holds for type III$_1$ factors, from maximal violation in every normal state of an algebra and its commutant. In the latter case, the decisive property is absorption of the hyperfinite type II$_1$ factor. A multipartite extension was developed by He et~al.\ \cite{HeMermin}, who characterized maximal Mermin violation in every normal state by the existence of a common sequence of asymptotic GHZ stabilizers.

Independent-source networks introduce another setting for Bell correlation. Independent-source network locality differs from ordinary Bell locality \cite{BGP,BRGP,TSCA,TPLR,Renou}. In operator-algebraic models, one must also separate source independence from the weaker factorization conditions imposed only on specified local algebras of parties. Recent convergent hierarchies for the commuting-operator bilocal scenario have been established \cite{LG,RXL}.  The general commuting-network framework of Yang, Hou, and He \cite{YHH} motivates the independent-set formulation used here. These results address the characterization of correlations. The present manuscript addresses a different question: for a fixed represented family of algebras, which structural and state assumptions force the optimized network functional to be maximal? 

Our analysis keeps three types of information explicit. The independence-constrained commuting model (IC-CAM) specifies party algebras and factorization on independent sets. The source-supported model (SS-CAM) additionally specifies source Hilbert spaces and support containments. The full complementary-port model (FCP-CAM) assigns the two full commutants of each bipartite source to its endpoints. Independent-source product states, products over selected support blocks, and states compatible only on selected party algebras are distinguished throughout. The main conclusions reflect these distinctions, and every result below names the model in which it is proved. A result stated for the IC-CAM holds in all three models, and a result stated for the SS-CAM holds in the FCP-CAM.

The three models acquire a geometric meaning in quantum field theory. When the two ends of each source are complementary wedges, wedge duality yields a standard FCP-CAM and maximal violation in every normal compatible state. When the regions are pulled apart, the leaf algebras do not change up to unitary equivalence, but the configuration is only an SS-CAM. We show that the vacuum value then decays with the mass gap, that the lowest value over normal source-product states counts the sources with complementary wedges, and that violation still occurs in a dense set of states. The key tool for the decay estimate is a bound in the IC-CAM by a maximal correlation coefficient (Theorem~\ref{thm:corr}).

This paper builds on our earlier work. The three-algebra description of entanglement swapping was introduced in \cite{ZYHH} and the general network model and its inequalities in \cite{YHH}. From \cite{YHH} we take the compatible bound \cite[Theorem~3.1]{YHH}, the bound for abelian selected algebras \cite[Theorem~3.2]{YHH}, and the elementary properties of the optimized value \cite[Corollary~3.4]{YHH}. We quote these results without proof. Maximal violation in a given faithful state was characterized there by copies of $M_2(\C)$ in the selected algebras \cite[Theorem~4.1, Corollary~4.2]{YHH}. The present paper concerns the separation of the three models, uniform values over classes of normal states and their relation to strong stability, and the dependence on spacetime regions.

Section~\ref{sec:reviews} reviews the structural inputs and fixes the CHSH convention. Section~\ref{sec:models} defines the three model levels and the network functional. Section~\ref{sec:chain} treats two-source chains and stars; Section~\ref{sec:general} establishes the general-network results.  Section~\ref{sec:qft} realizes the three models by free quantum fields.

\section{Reviews}\label{sec:reviews}

\subsection{CHSH normalization for commuting algebras}
Let $\M_A,\M_C\subseteq\B(H)$ be commuting von Neumann algebras, and let $\omega$ be a state on $\B(H)$. Define
\begin{equation}\label{eq:chsh}
\beta_\omega(\M_A,\M_C)=\sup_{A_x,D_y}|\omega(FD_0+GD_1)|,\qquad F=\frac{A_0+A_1}{2},\quad G=\frac{A_0-A_1}{2},
\end{equation}
where $A_x\in\M_A$ and $D_y\in\M_C$ are self-adjoint contractions. For every state $\omega$,
\begin{equation}\label{eq:chshbounds}
1\le \beta_\omega(\M_A,\M_C)\le\sqrt2 .
\end{equation}
Indeed, Cauchy--Schwarz for the state gives
\[
|\omega(FD_0+GD_1)|\le\sqrt{\omega(F^2)}+\sqrt{\omega(G^2)}\le\sqrt{2\omega(F^2+G^2)}\le\sqrt2,
\]
since $F^2+G^2=(A_0^2+A_1^2)/2\le I$. Identity settings prove the lower bound.

The upper bound is the normalized Tsirelson bound \cite{Tsirelson}. The conventional CHSH expression without the factor $1/2$ has classical bound $2$ and quantum bound $2\sqrt2$. Our convention has bounds $1$ and $\sqrt2$.

The following are the Summers--Werner structural statements. They concern a bipartite pair $(\M,\M')$ and precede the choice of a network model.

\begin{theorem}[Summers--Werner \cite{SW3}]\label{thm:SWvector}
Let $K$ be a separable Hilbert space, and let $\M\subseteq\B(K)$ be a type III$_1$ factor. The commutant $\M'$ is taken in $\B(K)$. For every unit vector $\xi\in K$, define $\omega_\xi(T)=\langle\xi,T\xi\rangle$. Then
\[
\beta_{\omega_\xi}(\M,\M')=\sqrt2 .
\]
\end{theorem}

Let $R$ be the hyperfinite type II$_1$ factor. A factor $\M$ is \emph{strongly stable} when $\M\cong\M\vt R$. The following structural inputs are quoted, not reproved.

\begin{theorem}[Summers--Werner \cite{SW3}]\label{thm:SWnormal}
Let $K$ be a separable Hilbert space and let $\M\subseteq\B(K)$ be a factor admitting a cyclic and separating vector. Let $R$ denote the hyperfinite type II$_1$ factor. Then the following are equivalent:
\begin{enumerate}[label=(\roman*)]
\item $\M$ is normally $*$-isomorphic to $\M\vt R$.
\item $\beta_\varphi(\M,\M')=\sqrt2$ for every normal state $\varphi$ on $\B(K)$.
\end{enumerate}
Here $\M'$ is the commutant on $K$, and the supremum in $\beta$ is over self-adjoint contractions. When these conditions hold, there is one sequence $A_{0,k},A_{1,k}\in\M$ and $D_{0,k},D_{1,k}\in\M'$ of self-adjoint contractions such that
\[
\varphi\Big(\tfrac12(A_{0,k}+A_{1,k})D_{0,k}+\tfrac12(A_{0,k}-A_{1,k})D_{1,k}\Big)\longrightarrow\sqrt2
\]
for every normal state $\varphi$ on $\B(K)$.
\end{theorem}

\subsection{Independent sources and the commuting bilocal literature}

The algebraic formulation of quantum field theory \cite{HK} organizes observables by commuting local algebras rather than by a tensor factorization into spatial regions. Early analyses of local types and free-field algebras \cite{Kadison,Araki1,Araki2} explain why general von Neumann factors arise naturally. Bisognano and Wichmann \cite{BW1,BW2} establish relations between modular structure, spacetime transformations, and duality under their field-theoretic hypotheses.
There are several inequivalent meanings of independence for operator algebras. Florig and Summers \cite{FS} compare statistical independence properties, while Hamhalter and Jin \cite{HJ} study operational independence through extensions of completely positive maps and tensor products. Fine \cite{Fine} relates joint distributions, commuting observables, and Bell constraints in the binary setting. The relation between tensor-product and commuting correlation models is studied through operator-algebraic approximation questions by Junge et al.\ \cite{JNPPSW} and Ozawa \cite{Ozawa}. Kuramochi's analysis of channels with general outcome algebras \cite{Kuramochi} likewise illustrates why the chosen operator-algebraic tensor product and normality conditions must be stated when discussing compatibility. The above theories are helpful for considering the independence of sources of a quantum network based on commuting algebras.

To study the commuting algebraic model of quantum networks, Branciard and collaborators \cite{BGP,BRGP} formulate bilocality for two independent sources and derive nonlinear constraints on entanglement-swapping correlations. Tavakoli et al.\ \cite{TSCA} develop related inequalities for stars. Ref.~\cite{TPLR} reviews the broader network setting. Ligthart and Gross \cite{LG} prove completeness of inflation and polarization hierarchies for the quantum bilocal scenario in a commuting-operator formulation. Renou, Xu, and Ligthart \cite{RXL} establish convergent NPA-like hierarchies for that scenario. Zheng et al.\ \cite{ZYHH} study the bilocal scenario using three mutually commuting von Neumann algebras. Yang, Hou, and He \cite{YHH} introduce a general-network formulation through commuting party algebras and factorization on independent sets. We retain that distinction between algebraic commutation and state factorization and add explicit source-support and port data when structural arguments require them.

\section{Three commuting-algebra network models}\label{sec:models}
Throughout this paper, all Hilbert spaces are  separable. A network can be represented by a graph consisting of a set $V$ of parties and a set \(E\) of sources, where each source \(e\in E\) is associated with a nonempty set of recipients \(V(e)\subseteq V\).
 Take $E(v)=\{e:v\in V(e)\}$. We use $N=|V|$, $m=|E|$, and $h=|S|$ to denote the number of parties, the number of sources, and the size of the selected independent set, respectively. A nonempty set $S\subseteq V$ is called an \emph{independent set} if $E(u)\cap E(v)=\varnothing$ for all distinct $u,v\in S$.

\subsection{Independence-constrained commuting-algebra model}

We first fix some notation. Let $\tau$ be a state on $\B(H)$. A normal state on this algebra is given by a positive trace-class operator of trace one. The state $\tau$ is said to be faithful on $\N$ if, for every $T\in\N$, $\tau(T^*T)=0$ implies $T=0$. Throughout this paper, a standard factor refers to a factor that admits a cyclic and separating vector in the given representation.

\begin{definition}[Independence-constrained commuting-algebra model: IC-CAM]
For the specified network, an IC-CAM configuration is a family of pairwise commuting  von Neumann algebras $\{\M_{A_v}:v\in V\}\subseteq\B(H)$, where its independence-compatible network states are states $\tau$ on $\N=\bigvee_{v\in V}\M_{A_v}$ such that, for every independent set $S$,
\begin{equation}\label{eq:compat}
\tau\Big(\prod_{v\in S}T_v\Big)=\prod_{v\in S}\tau(T_v),\qquad T_v\in\M_{A_v}.
\end{equation}
For a fixed $S$, a state satisfying this condition is called \emph{$S$-compatible}.
\end{definition}

This is the network model of \cite[Definition~2.2]{YHH}. The definition expresses necessary independence constraints on the parties.

\subsection{Source-supported commuting-algebra model}
\begin{definition}[Source-supported commuting-algebra model: SS-CAM]
An SS-CAM configuration is an IC-CAM configuration together with separable source spaces $H_e$, an identification $H=\bigotimes_{e\in E}H_e$, and the containments
\begin{equation}\label{eq:support}
\M_{A_v}\subseteq\B\Big(\bigotimes_{e\in E(v)}H_e\Big)\otimes I .
\end{equation}
Its normal independent-source states have the form
\begin{equation}\label{eq:sourceprod}
\tau=\bigotimes_{e\in E}\tau_e,\qquad \tau_e\ \text{normal on }\B(H_e).
\end{equation}
Such states satisfy Eq. \eqref{eq:compat} for every independent set. Other state classes on the same supported configuration will always be specified explicitly.
\end{definition}

Keeping the algebras and their supports fixed, we further consider states more general than those given in Eq.~\eqref{eq:sourceprod}. For an independent set $S$, let
\[
H_v=\bigotimes_{e\in E(v)}H_e,\qquad H_0=\bigotimes_{e\notin\bigcup_{v\in S}E(v)}H_e .
\]
After permuting the tensor factors, we have $H=(\bigotimes_{v\in S}H_v)\otimes H_0$. We define a normal \emph{support-block-product state} to be a state of the form
\begin{equation}\label{eq:blockprod}
\tau=\Big(\bigotimes_{v\in S}\varphi_v\Big)\otimes\varphi_0,
\end{equation}
where $\varphi_v$ and $\varphi_0$ are normal states on $\B(H_v)$ and $\B(H_0)$, respectively. The following implications hold
\begin{equation}\label{eq:implications}
\text{source product}\ \Longrightarrow\ \text{support-block product}\ \Longrightarrow\ S\text{-compatibility}.
\end{equation}

\subsection{Full complementary-port commuting-algebra model}
The full-port condition is an algebraic condition. Standardness of the source representations is an additional hypothesis.

\begin{definition}[Full complementary-port commuting-algebra model: FCP-CAM]
An FCP-CAM configuration is an SS-CAM configuration with bipartite sources. For each source $e=\{u,w\}$ choose a factor $\mathcal M_e\subseteq\mathcal B(H_e)$ and an orientation of $e$, and set $\mathcal P_{e,u}=\mathcal M_e$, $\mathcal P_{e,w}=\mathcal M_e'$, where $\mathcal M_e'$ is the commutant in $\mathcal B(H_e)$. The party algebras are
\begin{equation}\label{eq:fcp}
\M_{A_v}=\Big(\bigotimes_{e\in E(v)}\mathcal{P}_{e,v}\Big)\otimes I=\N_v\otimes I .
\end{equation}
The commutant is taken on the individual source space. A standard FCP-CAM configuration is one for which every $\M_e$ admits a cyclic and separating vector on $H_e$. Normal independent-source states are given by \eqref{eq:sourceprod}; other normal states may be studied on the same algebraic configuration.
\end{definition}

For type I algebras on $K_{e,u}\otimes K_{e,w}$, the full ports $\B(K_{e,u})\otimes I$ and $I\otimes\B(K_{e,w})$ give an FCP-CAM configuration. This representation is standard when $\dim K_{e,u}=\dim K_{e,w}$.

\subsection{Examples: swapping, stars, triangles, and cycles}
\begin{example}[Entanglement swapping network]\label{ex:chain}
In the entanglement-swapping network, we denote the two sources by $e_1=\{A,B\}$ and $e_2=\{B,C\}$, where $\{A,C\}$ is an independent set. In this configuration, the algebras $\M_A,\M_B,\M_C$ commute pairwise. Any independence-compatible state in this configuration satisfies $\tau(ac)=\tau(a)\tau(c)$. In an SS-CAM, we have $H=H_1\otimes H_2$ and
\[
\M_A=\M_1\otimes I,\qquad \M_C=I\otimes\M_2,\qquad \M_B=\D\subseteq\M_1'\vt\M_2' .
\]
The above inclusion follows from the fact that $\M_B$ commutes with both endpoint algebras. The FCP-CAM corresponds to the case in which the above inclusion becomes an equality, namely,
\begin{equation}\label{eq:chainfcp}
\M_A=\M_1\otimes I,\qquad \M_B=\M_1'\vt\M_2',\qquad \M_C=I\otimes\M_2 .
\end{equation}
Replacing $(\M_2,\M_2')$ with $(\M_2',\M_2)$ yields an alternative notation for this chain network, with $\M_B=\M_1'\vt\M_2$ and $\M_C=I\otimes\M_2'$.
\end{example}

\begin{example}[Star network]
In a star network, let $V=\{0,1,\dots,h\}$ and $e_i=\{0,i\}$. In this configuration, any independence-compatible state factorizes jointly over all leaves. In an SS-CAM, each leaf $i$ has support $\{e_i\}$, while the hub has support $\{e_1,\dots,e_h\}$. When each leaf $i$ is assigned the full algebra $\M_i\otimes I$, the algebra of the hub may be any von Neumann subalgebra $\D\subseteq\bigotimes_i\M_i'$. In an FCP-CAM, the algebra of the hub is the entire tensor product $\bigotimes_i\M_i'$.
\end{example}

\begin{example}[Triangle network]
In a triangle network, we denote the three sources by $e_1=\{A,B\}$, $e_2=\{B,C\}$, and $e_3=\{C,A\}$. An FCP-CAM can be represented as
\begin{equation}\label{eq:triangle}
\begin{aligned}
\M_A&=\M_{AB}\vt\C I\vt\M_{CA}',\\
\M_B&=\M_{AB}'\vt\M_{BC}\vt\C I,\\
\M_C&=\C I\vt\M_{BC}'\vt\M_{CA}.
\end{aligned}
\end{equation}
In an SS-CAM, each party may choose a smaller algebra acting on the tensor product of the Hilbert spaces associated with its two incident sources, provided that the algebras of the parties remain pairwise commuting. At the IC-CAM level, every independent set is a singleton, so the factorization condition imposes no restriction on the state.
\end{example}

\begin{example}[Cycle network]
For a cycle network $C_N$ with $N\ge3$, let $e_j=\{j,j+1\}$ for each $j\in\{1,2,\dots,N\}$, with indices understood modulo $N$. In an FCP-CAM, source $e_j$ supplies the algebra $\M_j$ to vertex $j$ and the algebra $\M_j'$ to vertex $j+1$. Thus, the algebra associated with vertex $v$ is $\M_{v-1}'\vt\M_v$, acting on $H_{v-1}\otimes H_v$. An SS-CAM retains these supports but allows smaller, pairwise commuting algebras. An IC-CAM requires only that the algebras of the parties commute pairwise and that the state factorize over any selected set of pairwise nonadjacent vertices.
\end{example}

\subsection{Network Bell correlation functional}
Select an independent set $S$ for any given network, put $h=|S|$, and set
\[
\N=\bigvee_{v\in V}\M_{A_v},\qquad \N_{\Sbar}=\bigvee_{w\notin S}\M_{A_w},
\]
where an empty join means $\C I$. For self-adjoint contractions $A_{v,x}\in\M_{A_v}$, $x=0,1$, and $B_y\in\N_{\Sbar}$, $y=0,1$, define
\begin{gather}
F_v=(A_{v,0}+A_{v,1})/2,\qquad G_v=(A_{v,0}-A_{v,1})/2,\label{eq:FG}\\
I_\tau=\tau\Big(B_0\prod_{v\in S}F_v\Big),\qquad J_\tau=\tau\Big(B_1\prod_{v\in S}G_v\Big),\label{eq:IJ}\\
\Sc_\tau=|I_\tau|^{1/h}+|J_\tau|^{1/h},\qquad \Sc_\tau^*=\sup_{A_{v,x},B_y}\Sc_\tau .\label{eq:Sfunctional}
\end{gather}

Arbitrary $B_y\in\N_{\Sbar}$ constitute the \emph{aggregate} measurement convention. The \emph{local} convention requires
\[
B_y=\prod_{w\notin S}B_{w,y},\qquad B_{w,y}=B_{w,y}^*\in\M_{A_w},\quad \|B_{w,y}\|\le1 .
\]
Write its supremum over such measurement operators as $\Sc^*_{\tau,\mathrm{loc}}$, then we have $\Sc^*_{\tau,\mathrm{loc}}\le\Sc^*_\tau$. They coincide when $|\Sbar|=1$. 

For clarity, we make the following remarks. All measurement operators are self-adjoint contractions. Thus, a binary observable $A$ corresponds to the two effects $(I+A)/2$ and $(I-A)/2$. In taking the supremum $\Sc^*_\tau$, we allow $B_y$ to be any self-adjoint contraction in $\N_{\Sbar}$, whereas in taking the supremum $\Sc^*_{\tau,\mathrm{loc}}$, we restrict $B_y$ to a product of local self-adjoint contractions. Neither measurement convention, by itself, requires $B_0$ and $B_1$ to be jointly measurable. Unless otherwise stated, a global normal state refers to a normal state on the given algebra $\B(H)$. Independence of the sources is an additional condition imposed on the state. By a common sequence of measurement settings, we mean a sequence chosen independently of $\tau$ such that the corresponding sequence of functional values converges for every fixed normal state $\tau$.

\begin{remark}[Comparison with \cite{YHH}]\label{rem:YHH}
The functional \eqref{eq:Sfunctional} is that of \cite[Eq.~(3.2)]{YHH} up to normalization. There $F_v$ and $G_v$ are defined without the factor $1/2$, so all values are twice ours, and the bounds $2$ and $2\sqrt2$ become $1$ and $\sqrt2$. Two further differences are harmless.
\begin{enumerate}[label=(\alph*)]
\item In \cite{YHH} the observables have spectrum in $\{1,-1\}$. Let $A\in\M$ be a self-adjoint contraction and let $\lambda$ be Lebesgue measure on $[0,1]$. Functional calculus gives a self-adjoint unitary $\widetilde A=\mathrm{sgn}(A\otimes1-1\otimes(2t-1))$ in $\M\vt L^\infty[0,1]$, where $\mathrm{sgn}(0)=1$, and $(\mathrm{id}\vt\lambda)(\widetilde A)=A$. Apply this at every party with its own copy of $[0,1]$, and replace $\tau$ by its composition with the slice map. Each party enters every monomial of $I_\tau$ and $J_\tau$ through one observable, so both numbers are unchanged. Commutation, $S$-compatibility and commutativity of a party algebra are preserved.
\item In \cite{YHH} the unselected observables are products of local ones. Let $\tau$ factorize over $S$. Regard $\N_{\Sbar}$ as the algebra of a single hub that shares one source with each $v\in S$. The state $\tau$ is then a network state of this star, and the results of \cite{YHH} apply to aggregate settings.
\end{enumerate}
\end{remark}

\subsection{Model conventions}\label{sec:conv}
Every FCP-CAM is an SS-CAM, and every SS-CAM is an IC-CAM. An upper bound proved for a larger model therefore holds in the smaller ones. The label at the head of each statement names the weakest model in which it is proved, and labels inside a statement refer to its individual parts. Three points should be kept in mind.
\begin{itemize}
\item \emph{IC-CAM algebras, arbitrary states} means that only the commuting party algebras of an IC-CAM are used. The factorization \eqref{eq:compat} is then not required. When it is required, we say that the state is $S$-compatible.
\item \emph{SS-CAM} means that source spaces and supports are fixed. The states are source-product or support-block-product states, as specified.
\item \emph{Standard FCP-CAM} means that every source factor also has a cyclic and separating vector. All equivalences with strong stability are proved in this model.
\end{itemize}
Table~\ref{tab:models} lists the main results by model.

\begin{table}[ht]
\centering\small
\begin{tabularx}{\textwidth}{>{\raggedright\arraybackslash}p{0.13\textwidth}>{\raggedright\arraybackslash}X>{\raggedright\arraybackslash}X>{\raggedright\arraybackslash}X}
\toprule
 & Swapping and stars & General networks & Free fields\\
\midrule
IC-CAM & Thms.~\ref{thm:chain}(i), \ref{prop:chainrange}(i)--(iii), \ref{thm:chainconv}(a),(b) & Thms.~\ref{thm:general}, \ref{thm:located}, \ref{prop:range}, \ref{prop:kabelian}, \ref{thm:constant}; Props.~\ref{prop:abelian}, \ref{prop:globalcommutant} & Thm.~\ref{thm:corr}; Prop.~\ref{prop:singlefield}\\
SS-CAM & Thms.~\ref{thm:chain}(ii),(iii), \ref{prop:chainrange}(iv), \ref{thm:chainconv}(c), \ref{thm:restricted}, \ref{thm:starconv}(a),(b),(d); Prop.~\ref{prop:starrange} & Thms.~\ref{thm:ssbound}, \ref{thm:placement}, \ref{thm:structure}; Cor.~\ref{cor:necessary} & Thms.~\ref{thm:vacuum}, \ref{thm:transition}, \ref{thm:geometry}, \ref{thm:generic}; Cor.~\ref{cor:distance}\\
FCP-CAM & Thms.~\ref{thm:chain}(iv), \ref{thm:chainconv}(d), \ref{thm:star}, \ref{thm:III1}, \ref{thm:starconv}(c), \ref{thm:mixedstar} & Lem.~\ref{lem:blockcommutant}; Thm.~\ref{thm:fcp} & Thms.~\ref{thm:qft}, \ref{thm:qftgraph}\\
\bottomrule
\end{tabularx}
\caption{The model in which each result is proved.}\label{tab:models}
\end{table}

\section{Entanglement swapping and star networks}\label{sec:chain}

In this section, we first discuss Bell inequalities for entanglement-swapping networks in the IC-CAM, the SS-CAM and the FCP-CAM. We then extend the discussion to star networks.

\subsection{Entanglement swapping networks}

Consider $A-B-C$, with source $e_1=\{A,B\}$ and source $e_2=\{B,C\}$. The independent set is $S=\{A,C\}$, so $h=2$. In the IC-CAM, take three pairwise commuting algebras $\M_A,\M_B,\M_C\subseteq\B(H)$ and a state satisfying
\begin{equation}\label{eq:ACfactor}
\tau(ac)=\tau(a)\tau(c)\qquad(a\in\M_A,\ c\in\M_C).
\end{equation}

In an SS-CAM, specify $H=H_1\otimes H_2$, a normal independent-source state $\tau=\varphi_1\otimes\varphi_2$, and endpoint algebras $\M_i\subseteq\B(H_i)$. With these source spaces and endpoint algebras fixed, the SS-CAM has the form
\begin{equation}\label{eq:chainss}
\M_A=\M_1\otimes I,\qquad \M_B=\D\subseteq\M_1'\vt\M_2',\qquad \M_C=I\otimes\M_2 .
\end{equation}
Conversely, any von Neumann algebra $\D$ on $H$ with $\D\subseteq\M_1'\vt\M_2'$ defines a supported commuting chain. Every source-product state satisfies Eq. \eqref{eq:ACfactor}. The full complementary-port condition of the FCP-CAM is  $\D=\M_1'\vt\M_2'$ for these specified endpoints. Indeed, commutation gives
\[
\M_B\subseteq(\M_A\vee\M_C)'=(\M_1\vt\M_2)'=\M_1'\vt\M_2' .
\]
Conversely, every element of that tensor product commutes with both endpoints, so any such $\D$ is allowed. Finally,  we get
\[
(\varphi_1\otimes\varphi_2)((a\otimes I)(I\otimes c))=\varphi_1(a)\varphi_2(c).
\]
Thus full access of $B$ to the two companion ports, as in the FCP-CAM, means equality in \eqref{eq:chainss}.

Next we formulate the bilocal inequality for three commuting party algebras, that is, already at the IC-CAM level, and discuss its maximal violation in each of the three models. The bilocal functional is
\begin{equation}\label{eq:bilocal}
\Sc_\tau=\sqrt{|I_\tau|}+\sqrt{|J_\tau|},
\end{equation}
where
\begin{align*}
&I_\tau=\tau(F_AB_0F_C),\quad J_\tau=\tau(G_AB_1G_C),\\
&F_A=\tfrac12(A_0+A_1),\quad G_A=\tfrac12(A_0-A_1),\\
&F_C=\tfrac12(C_0+C_1),\quad G_C=\tfrac12(C_0-C_1).
\end{align*}
It follows from $|\Sbar|=1$ that we obtain $\Sc^*_{\tau,\mathrm{loc}}=\Sc^*_\tau$.

In the following theorem, we establish the bounds of Bell inequalities in entanglement swapping networks on the above three different models.

\begin{theorem}\label{thm:chain}
For a commuting triple of von Neumann algebras, let $\Sc^*_\tau$ be the supremum of $\sqrt{|\tau(F_AB_0F_C)|}+\sqrt{|\tau(G_AB_1G_C)|}$ over self-adjoint contractions at the three parties. The following assertions hold.
\begin{enumerate}[label=(\roman*)]
\item (IC-CAM) For every state $\tau$ on the generated algebra, $1\le\Sc^*_\tau\le\sqrt2$. For states satisfying \eqref{eq:ACfactor} this is contained in \cite[Corollary~3.4]{YHH}. For a classical two-source chain with independent sources, every admissible setting satisfies $\Sc\le1$ \cite[Theorem~3.2]{YHH}.
\item (SS-CAM.) Let $H=H_1\otimes H_2$, with nonzero separable source spaces, and fix von Neumann algebras $\M_i\subseteq\B(H_i)$ and $\D\subseteq\M_1'\vt\M_2'$. Use the party algebras $\M_A=\M_1\otimes I$, $\M_B=\D$, and $\M_C=I\otimes\M_2$. For normal states $\varphi_i$ on $\B(H_i)$,
\begin{equation}\label{eq:chainbound}
\Sc^*_{\varphi_1\otimes\varphi_2}\le2^{1/4}\min_{i=1,2}\beta_{\varphi_i}(\M_i,\M_i')^{1/2}.
\end{equation}
\item (SS-CAM with standard factors.) In the fixed configuration of (ii), suppose that each $\M_i$ is a factor with a cyclic and separating vector. If $\Sc^*_{\varphi_1\otimes\varphi_2}=\sqrt2$ for every pair of normal source states, both factors are strongly stable.
\item (Standard FCP-CAM.) Under the factor and standardness assumptions of (iii), suppose in addition that $\D=\M_1'\vt\M_2'$. The following three conditions are equivalent: 1) both $\M_i$ are strongly stable; 2) every normal source-product state has optimized value $\sqrt2$; 3) every normal state on $\B(H_1\otimes H_2)$ has that value.
\end{enumerate}
\end{theorem}

Before the proof of this theorem, let us show a remark and lemma.

\begin{remark}
    
The next construction concerns a single source and is used later in the SS-CAM and the FCP-CAM. We first explain how strong stability produces a spatial factor--commutant decomposition. Let $\M\subseteq\B(K)$ be strongly stable with a cyclic and separating vector, and let $\M_0\subseteq\B(K_0)$ be a standard copy of $\M$. Equip the hyperfinite type II$_1$ factor $R$ with its standard tracial representation on $H_R$. Strong stability gives a normal $*$-isomorphism $\M\cong\M_0\vt R$. Both representations are standard, so uniqueness of standard form \cite{Haagerup} supplies a unitary $U:K\to K_0\otimes H_R$ satisfying
\[
U\M U^*=\M_0\vt R,\qquad U\M'U^*=\M_0'\vt R' .
\]
The second equality follows by taking commutants. Thus this spatial decomposition follows from the hypotheses.

A concrete standard trace representation of $R$ is given by
\[
H_R=\bigotimes_{j=1}^\infty(\C^2\otimes\C^2,\Phi),\qquad \Phi=\frac{|00\rangle+|11\rangle}{\sqrt2}.
\]
The reference vector in each tensor factor is $\Phi$, and the linear span of the finitely excited tensors is dense in $H_R$. The matrix algebras on all the left qubits together generate $R$, and the matrix algebras on all the right qubits together generate $R'$. This is exactly the GNS representation of the infinite tensor product of $M_2(\C)$ with respect to the trace. Let $Z=\mathrm{diag}(1,-1)$ and $X=\begin{psmallmatrix}0&1\\1&0\end{psmallmatrix}$. For the $k$-th pair of qubits, write $Z_k,X_k$ for the operators acting on the left qubit and $\widehat Z_k,\widehat X_k$ for the operators acting on the right qubit, with the identity in every other position. The two stabilizers $Z_k\widehat Z_k$ and $X_k\widehat X_k$ commute with each other, and both leave $\Phi$ invariant.
\end{remark}

\begin{lemma}[One source]\label{lem:bellpairs}
Let $K$ be a separable Hilbert space. Let $\M\subseteq\B(K)$ be a strongly stable factor with a cyclic and separating vector. There exist sequences of self-adjoint unitaries
\[
Z_k,X_k\in\M,\qquad \widehat Z_k,\widehat X_k\in\M',\qquad k\in\mathbb{N},
\]
such that, for every $k$,
\[
Z_kX_k=-X_kZ_k,\qquad \widehat Z_k\widehat X_k=-\widehat X_k\widehat Z_k .
\]
With the commutant taken in $\B(K)$, one has
\begin{equation}\label{eq:stabconv}
Z_k\widehat Z_k\sconv I_K,\qquad X_k\widehat X_k\sconv I_K .
\end{equation}
Moreover,
\[
Q_k=\tfrac14(I+Z_k\widehat Z_k)(I+X_k\widehat X_k)
\]
is a projection and $Q_k\sconv I_K$. All these sequences are independent of any choice of state.
\end{lemma}

\begin{proof}
For $Z_k\widehat Z_k$ and $X_k\widehat X_k$, their common $+1$ projection is
\[
Q_k=\frac{(I+Z_k\widehat Z_k)(I+X_k\widehat X_k)}{4}.
\]
It is the projection onto $\C\Phi$ on the $k$-th four-dimensional pair space, amplified by identities. For every finite-excitation tensor, $Q_k$ acts as the identity for all sufficiently large $k$. Those tensors have dense span, and $\|Q_k\|\le1$, so $Q_k\sconv I$. For either stabilizer $T_k$,
\[
\|(T_k-I)\xi\|=\|(T_k-I)(I-Q_k)\xi\|\le2\|(I-Q_k)\xi\|\longrightarrow0 .
\]
Amplification by $K_0$, followed by conjugation with $U^*$, proves the assertion on the original Hilbert space $K$.
\end{proof}

Next we show the proof of Theorem 

\begin{proof}[Proof of Theorem~\ref{thm:chain}]
For (i), Cauchy--Schwarz and $\|B_y\|\le1$ give
\[
|I_\tau|\le\sqrt{\tau(F_A^2)\tau(F_C^2)},\qquad |J_\tau|\le\sqrt{\tau(G_A^2)\tau(G_C^2)}.
\]
Since $F_X^2+G_X^2\le I$ for $X\in\{A,C\}$, the Cauchy--Schwarz inequality gives again $|I_\tau|+|J_\tau|\le1$. Consequently
\[
\big(\sqrt{|I_\tau|}+\sqrt{|J_\tau|}\big)^2\le2(|I_\tau|+|J_\tau|)\le2 .
\]
Identity settings yield one. This argument does not use \eqref{eq:ACfactor}. The classical statement is the case of abelian party algebras in \cite[Theorem~3.2]{YHH}.

For (ii), take
\[
T_0=(\mathrm{id}\vt\varphi_2)(B_0F_C),\qquad T_1=(\mathrm{id}\vt\varphi_2)(B_1G_C).
\]
These are self-adjoint elements of $\M_1'$. For any unit vector $\xi\in H_1$,
\[
|\langle\xi,T_0\xi\rangle|^2\le(\omega_\xi\otimes\varphi_2)(B_0^2)\,(\omega_\xi\otimes\varphi_2)(F_C^2)\le\varphi_2(F_C^2).
\]
Hence $\|T_0\|\le\sqrt{\alpha_C}$, with $\alpha_C=\varphi_2(F_C^2)$; likewise $\|T_1\|\le\sqrt{\gamma_C}$. Write $T_0=\sqrt{\alpha_C}D_0$ and $T_1=\sqrt{\gamma_C}D_1$, taking $D_y=0$ when the multiplier vanishes. Set $x=|\varphi_1(F_AD_0)|$ and $z=|\varphi_1(G_AD_1)|$. Then $x+z\le\beta_{\varphi_1}(\M_1,\M_1')$, and
\[
\Sc_\tau=\sqrt{x}\,\alpha_C^{1/4}+\sqrt{z}\,\gamma_C^{1/4}\le\sqrt{x+z}\sqrt{\sqrt{\alpha_C}+\sqrt{\gamma_C}}\le2^{1/4}\sqrt{\beta_{\varphi_1}(\M_1,\M_1')}.
\]
Exchange the two algebras to obtain the other bound.

For (iii), fix any normal $\varphi_1$, choose any normal $\varphi_2$, and apply \eqref{eq:chainbound}; maximality forces $\beta_{\varphi_1}(\M_1,\M_1')\ge\sqrt2$, hence equality. The same holds for all normal states on $\B(H_2)$. It follows from Theorem~\ref{thm:SWnormal} that the source factors are strongly stable.

For (iv), all-global-normal-state maximality implies source-product maximality by restriction, and (iii) then implies strong stability. Conversely, apply Lemma~\ref{lem:bellpairs} to each strongly stable source factor. Let $Z_{i,k},X_{i,k}\in\M_i$ and $\widehat Z_{i,k},\widehat X_{i,k}\in\M_i'$ be its operators. Use $(Z_{i,k}\pm X_{i,k})/\sqrt2$ at the endpoints and
\[
B_0^{(k)}=\widehat Z_{1,k}\otimes\widehat Z_{2,k},\qquad B_1^{(k)}=\widehat X_{1,k}\otimes\widehat X_{2,k}
\]
at $B$. For every normal global state, strong convergence gives $I_\tau^{(k)},J_\tau^{(k)}\to1/2$, so $\Sc_\tau^{(k)}\to\sqrt2$.
\end{proof}

Finally, we compare Theorem~\ref{thm:chain} with results about tripartite nonlocal correlation in \cite{HeMermin}. The comparison is made in the standard FCP-CAM. Suppose both source factors are strongly stable. Let $\tau=\varphi_1\otimes\varphi_2$ be a normal source-product state. Define
\[
T_{\mathrm M}=\tfrac12(A_0B_0C_0-A_0B_1C_1-A_1B_0C_1-A_1B_1C_0),\qquad \beta_{\mathrm M}(\tau)=\sup|\tau(T_{\mathrm M})|,
\]
where the supremum is over local self-adjoint contractions in the  three party algebras. Then
\[
\Sc^*_\tau=\sqrt2,\qquad \beta_{\mathrm M}(\tau)\le\frac{4}{\sqrt5}<2 .
\]
Indeed, the first equality follows from Theorem~\ref{thm:chain}(iv). For endpoint operators $a\otimes I$ and $I\otimes c$,
\[
\tau((a\otimes I)(I\otimes c))=\varphi_1(a)\varphi_2(c)=\tau(a\otimes I)\tau(I\otimes c).
\]
Theorem~4.5 of Ref.~\cite{HeMermin} therefore gives the Mermin bound. Thus maximality of the two-source functional does not imply maximal tripartite Mermin violation for the same input.

We now discuss the range of the bilocal functional over normal states. The definitions below use only the commuting party algebras of an IC-CAM. For an admissible setting $a=(A_x,B_y,C_z)$ of self-adjoint contractions at the three parties, define
\begin{equation}\label{eq:chainPQ}
P_a=F_AB_0F_C,\qquad Q_a=G_AB_1G_C,\qquad C_a=P_a+Q_a .
\end{equation}
These are self-adjoint contractions, $I_\tau=\tau(P_a)$, $J_\tau=\tau(Q_a)$, and $\Sc_\tau(a)=\sqrt{|\tau(P_a)|}+\sqrt{|\tau(Q_a)|}$. We call $C_a$ the \emph{chain Bell operator}. Replacing $(A_0,A_1)$ by $(A_1,A_0)$ changes $(P_a,Q_a)$ into $(P_a,-Q_a)$, and replacing it by $(-A_1,-A_0)$ gives $(-P_a,Q_a)$. Hence, for a fixed state, we may always assume $\tau(P_a),\tau(Q_a)\ge0$. By the proof of Theorem~\ref{thm:chain}(i),
\begin{equation}\label{eq:chainlinear}
|\sigma(P_a)|+|\sigma(Q_a)|\le1\qquad\text{for every state }\sigma\text{ and every admissible }a .
\end{equation}
For a class $\mathcal C$ of states, we write $\mathrm{ran}_{\mathcal C}(\Sc^*)=\{\Sc^*_\tau:\tau\in\mathcal C\}$. We denote by $\mathcal{NS}$ the set of all normal states on $\B(H)$. In an SS-CAM chain, we use $\mathcal{SP}$ to denote the set of all normal source-product states of the form $\varphi_1\otimes\varphi_2$.

\begin{theorem}\label{prop:chainrange}
Let $\M_A,\M_B,\M_C\subseteq\B(H)$ be commuting von Neumann algebras, and let $\Sc^*_\tau$ be the optimized value of \eqref{eq:bilocal}. Parts (i)--(iii) use only the algebras of an IC-CAM, except where an SS-CAM is named.
\begin{enumerate}[label=(\roman*)]
\item (IC-CAM) For all states $\tau,\sigma$ on $\B(H)$,
\[
|\Sc^*_\tau-\Sc^*_\sigma|\le2\|\tau-\sigma\|^{1/2}.
\]
Hence the value range of $\Sc^*$ on normal states $\mathrm{ran}_{\mathcal{NS}}(\Sc^*)$ is an interval contained in $[1,\sqrt2]$, and its supremum equals the supremum over all states on $\B(H)$. In an SS-CAM chain \eqref{eq:chainss}, the value range on normal source-product states $\mathrm{ran}_{\mathcal{SP}}(\Sc^*)$ is also an interval contained in $[1,\sqrt2]$.

\item (IC-CAM) Let $\tau$ satisfy \eqref{eq:ACfactor}. If $[A_0,A_1]=0$, then $\Sc_\tau\le2^{1/4}$. If moreover $[C_0,C_1]=0$, then $\Sc_\tau\le1$. In particular, if $\M_A$ is abelian then $\Sc^*_\tau\le2^{1/4}$, and if $\M_A,\M_C$ are both abelian then $\Sc^*_\tau=1$. The same holds with $A$ and $C$ interchanged.

\item (IC-CAM) If $\tau(ay)=\tau(a)\tau(y)$ for all $a\in\M_A$ and $y\in\M_B\vee\M_C$, then \eqref{eq:ACfactor} holds and $\Sc^*_\tau\le2^{1/4}$.

\item (SS-CAM) In an SS-CAM chain \eqref{eq:chainss}, let $\tau=\varphi_1\otimes\varphi_2$ be normal with $\beta_{\varphi_1}(\M_1,\M_1')=1$. Then $\Sc^*_\tau\le2^{1/4}$. 
\end{enumerate}
All bounds $2^{1/4}$ are sharp.
\end{theorem}

\begin{proof}
(i) The estimate is the case $h=2$ of \eqref{eq:holdercont}, see also \cite[Corollary~3.4]{YHH}. The normal state space is convex, hence norm connected, so its continuous image is an interval. It lies in $[1,\sqrt2]$ by Theorem~\ref{thm:chain}(i). For fixed $a$ the map $\tau\mapsto\Sc_\tau(a)$ is weak$^*$ continuous and normal states are weak$^*$ dense, which gives the statement on suprema. The source-product-state set $\mathcal{SP}$ is the continuous image of the product of two convex sets, since $\|\varphi_1\otimes\varphi_2-\psi_1\otimes\psi_2\|\le\|\varphi_1-\psi_1\|+\|\varphi_2-\psi_2\|$.

(ii) If $[A_0,A_1]=0$, joint functional calculus gives $|F_A|+|G_A|\le I$. Let $U$ be the self-adjoint contractive sign of $F_A$. Since $U$ and $|F_A|^{1/2}$ commute with $B_0$ and $F_C$, we have $F_AB_0F_C=|F_A|^{1/2}(UB_0)|F_A|^{1/2}F_C$. Cauchy--Schwarz and \eqref{eq:ACfactor} give
\[
|I_\tau|\le\tau(|F_A|)^{1/2}\tau(|F_A|F_C^2)^{1/2}=a_A\,\alpha_C^{1/2},\qquad a_A=\tau(|F_A|),\ \alpha_C=\tau(F_C^2).
\]
Likewise $|J_\tau|\le b_A\gamma_C^{1/2}$ with $b_A=\tau(|G_A|)$, $\gamma_C=\tau(G_C^2)$. Since $a_A+b_A\le1$ and $\alpha_C+\gamma_C\le1$,
\[
\Sc_\tau\le\sqrt{a_A}\,\alpha_C^{1/4}+\sqrt{b_A}\,\gamma_C^{1/4}\le\sqrt{a_A+b_A}\sqrt{\sqrt{\alpha_C}+\sqrt{\gamma_C}}\le2^{1/4}.
\]
If both endpoints have commuting settings, \cite[Theorem~3.2]{YHH} gives $\Sc_\tau\le1$, see Proposition~\ref{prop:abelian}.

(iii) Now $I_\tau=\tau(F_A)\tau(B_0F_C)$ with $|\tau(B_0F_C)|\le\alpha_C^{1/2}$, similarly for $J_\tau$. Moreover $|\tau(F_A)|+|\tau(G_A)|=\max_x|\tau(A_x)|\le1$, and the estimate of (ii) applies with $a_A=|\tau(F_A)|$, $b_A=|\tau(G_A)|$.

(iv) This is \eqref{eq:chainbound}. The hypothesis $\beta_{\varphi_1}(\M_1,\M_1')=1$ holds, for instance, if $\M_1$ is abelian, since then $|\varphi(FD_0+GD_1)|\le\varphi(|F|)+\varphi(|G|)\le1$, or if $\M_1=\B(K)\otimes I$ on $H_1=K\otimes K'$ and $\varphi_1$ is a product vector state, since then $|\varphi_1(FD_0+GD_1)|\le|\varphi_1(F)|+|\varphi_1(G)|\le1$.

Sharpness. Let source $2$ carry a Bell pair $\Phi$ with $\M_2=M_2(\C)\otimes I$, take $C_{0,1}=(Z\pm X)/\sqrt2$, $B_0=\widehat Z$, $B_1=\widehat X$, and let the endpoint $A$ use $A_0=I$, $A_1=0$. Then $F_A=G_A=I/2$, $I_\tau=J_\tau=2^{-3/2}$ and $\Sc_\tau=2\cdot2^{-3/4}=2^{1/4}$. If $\M_1=\C I$ (abelian), the source-product state $\varphi_1\otimes\omega_\Phi$ satisfies the hypotheses of (ii), (iii) and (iv) simultaneously, so all three bounds are attained.
\end{proof}

\begin{theorem}\label{thm:chainconv}
Let $\M_A,\M_B,\M_C\subseteq\B(H)$ be commuting von Neumann algebras on a separable $H$.
\begin{enumerate}[label=(\alph*)]
\item (IC-CAM) Suppose there are $a_k$ and real $p,q$ with $P_{a_k}\to pI$ and $Q_{a_k}\to qI$ in the weak operator topology. Put $s=\sqrt{|p|}+\sqrt{|q|}$. Then $|p|+|q|\le1$ and $s\le\sqrt2$. Furthermore, $s=\sqrt2$ if and only if $|p|=|q|=\frac12$. Moreover $\Sc_\tau(a_k)\to s$, hence $\Sc^*_\tau\ge s$, for every normal state $\tau$ on $\B(H)$. If $s=\sqrt2$, then $\Sc^*_\tau=\sqrt2$ for every normal state.
\item (IC-CAM) If some faithful normal state $\rho$ on $\B(H)$ satisfies $\Sc^*_\rho=\sqrt2$, then there are settings $a_k$ with
\[
C_{a_k}\sconv I,\qquad \rho(P_{a_k})\to\tfrac12,\qquad \rho(Q_{a_k})\to\tfrac12 .
\]
Consequently $\tau(C_{a_k})\to1$ for every normal state $\tau$. If, in addition, $P_{a_k}-Q_{a_k}\to0$ weakly, then $\Sc^*_\tau=\sqrt2$ for every normal state $\tau$.

\item (SS-CAM) In an SS-CAM chain \eqref{eq:chainss}, with arbitrary $\D\subseteq\M_1'\vt\M_2'$, suppose the hypothesis of (a) holds with value $s$. Then, for $i=1,2$ and every normal state $\varphi_i$ on $\B(H_i)$,
\begin{equation}\label{eq:chainbeta}
\beta_{\varphi_i}(\M_i,\M_i')\ge s^2/\sqrt2 .
\end{equation}
Consequently, if $s>2^{1/4}$, neither $\M_i$ is abelian or a type~I factor, and neither admits a normal state on $\B(H_i)$ that is a product state on $\M_i\vee\M_i'$. If $s=\sqrt2$ and both $\M_i$ are factors with cyclic and separating vectors, both are strongly stable. The threshold $2^{1/4}$ is sharp.

\item (Standard FCP-CAM.) In a standard full-port chain \eqref{eq:chainfcp} with factors $\M_1,\M_2$, the following are equivalent:
\begin{enumerate}[label=(\arabic*)]
\item $\M_1$ and $\M_2$ are strongly stable;
\item $\Sc^*_\tau=\sqrt2$ for every normal state $\tau$ on $\B(H_1\otimes H_2)$;
\item there are settings $a_k$ with $P_{a_k}\sconv\frac12I$ and $Q_{a_k}\sconv\frac12I$, hence $C_{a_k}\sconv I$;
\item there are settings $a_k$ with $P_{a_k}\to pI$, $Q_{a_k}\to qI$ weakly and $\sqrt{|p|}+\sqrt{|q|}=\sqrt2$.
\end{enumerate}
\end{enumerate}
\end{theorem}

\begin{proof}
(a) Since the weak operator and $\sigma$-weak topologies coincide on bounded sets, so $\tau(P_{a_k})\to p$ and $\tau(Q_{a_k})\to q$ for every normal $\tau$. Applying \eqref{eq:chainlinear} to any normal state and passing to the limit gives $|p|+|q|\le1$. Then $\sqrt{|p|}+\sqrt{|q|}\le\sqrt{2(|p|+|q|)}\le\sqrt2$, with equality exactly when $|p|=|q|=\frac12$. The upper bound $\sqrt2$ for all states is Theorem~\ref{thm:chain}(i).

(b) Choose sign-normalized $a_k$ with $\Sc_\rho(a_k)\to\sqrt2$, and put $x_k=\rho(P_{a_k})$, $y_k=\rho(Q_{a_k})$. Since $\sqrt{x_k}+\sqrt{y_k}\le\sqrt{2(x_k+y_k)}\le\sqrt2$, every limit point satisfies $x+y=1$ and $x=y$. Hence $x_k,y_k\to\frac12$ and $\rho(C_{a_k})\to1$. By \eqref{eq:chainlinear} applied to vector states, $\|C_{a_k}\|\le1$. Put $E_k=I-C_{a_k}$, so $0\le E_k\le2I$ and $E_k^2\le2E_k$. Write $\rho=\sum_jp_j|e_j\rangle\langle e_j|$ with $p_j>0$ and $\{e_j\}$ an orthonormal basis (so it has faithfulness). Then $\rho(E_k)\to0$ forces $\langle e_j,E_ke_j\rangle\to0$, hence $\|E_ke_j\|^2\le2\langle e_j,E_ke_j\rangle\to0$ for every $j$. Boundedness and density of $\mathrm{span}\{e_j\}$ give $E_k\sconv0$. The last statement follows from (a), since then $P_{a_k},Q_{a_k}\to\frac12I$ weakly.

(c) Fix $\varphi_1$ and any normal $\varphi_2$. By (a) and \eqref{eq:chainbound},
\[
s\le\Sc^*_{\varphi_1\otimes\varphi_2}\le2^{1/4}\beta_{\varphi_1}(\M_1,\M_1')^{1/2},
\]
which is \eqref{eq:chainbeta} for $i=1$; similarly for $i=2$. If $s>2^{1/4}$ then $\beta_{\varphi_i}>1$ for all normal $\varphi_i$. By the proof of Theorem~\ref{prop:chainrange}(iv), this is impossible for abelian $\M_i$, for a type~I factor (take a product unit vector), or in the presence of a normal product state. If $s=\sqrt2$ then $\beta_{\varphi_i}=\sqrt2$ for every normal $\varphi_i$, and Theorem~\ref{thm:SWnormal} gives strong stability.

(d) (1)$\Rightarrow$(3): in the construction of Theorem~\ref{thm:chain}(iv), $F_A=Z_{1,k}/\sqrt2$, $G_A=X_{1,k}/\sqrt2$, and similarly at $C$. Thus
\[
P_{a_k}=\tfrac12(Z_{1,k}\widehat Z_{1,k})(\widehat Z_{2,k}Z_{2,k})\sconv\tfrac12I,\qquad Q_{a_k}=\tfrac12(X_{1,k}\widehat X_{1,k})(\widehat X_{2,k}X_{2,k})\sconv\tfrac12I .
\]
(3)$\Rightarrow$(4) is trivial. (4)$\Rightarrow$(2) is from (a). (2)$\Rightarrow$(1) is from Theorem~\ref{thm:chain}(iv).
\end{proof}

\subsection{Star networks}

The above conclusions extend partially to star networks. We begin with the standard FCP-CAM. A star with $N=h+1\ge3$ parties has leaves $1,\dots,h$, one hub, and $h$ independent bipartite sources. Its maximal independent set of leaves has size $h=N-1$. There is only one unselected party, so aggregate and local optimization coincide. Let $\M_i\subseteq\B(H_i)$, $1\le i\le h$, be factors with cyclic and separating vectors. Put
\begin{equation}\label{eq:star}
H=\bigotimes_{i=1}^hH_i,\qquad \M_{A_i}=\M_i\otimes I_{\ne i},\qquad \M_{A_0}=\bigotimes_{i=1}^h\M_i' .
\end{equation}
For any state $\tau$ on $\B(H)$, define the star functional by
\begin{equation}\label{eq:starfunctional}
\Sc_\tau=\Big|\tau\Big(B_0\prod_{i=1}^hF_i\Big)\Big|^{1/h}+\Big|\tau\Big(B_1\prod_{i=1}^hG_i\Big)\Big|^{1/h}.
\end{equation}

\begin{theorem}\label{thm:star}
Fix an integer $h\ge2$ and nonzero separable spaces $H_i$. Let $\M_i\subseteq\B(H_i)$ be factors, each admitting a cyclic and separating vector. On $H=\bigotimes_{i=1}^hH_i$, take
\[
\M_{A_i}=\M_i\otimes I_{\ne i},\qquad \M_{A_0}=\bigotimes_{i=1}^h\M_i' .
\]
Let $\Sc^*_\tau$ be the supremum of the star functional \eqref{eq:starfunctional} over two self-adjoint contractions at each party. The following are equivalent:
\begin{enumerate}[label=(\roman*)]
\item Every $\M_i$ is strongly stable.
\item $\Sc^*_{\bigotimes_i\varphi_i}=\sqrt2$ for every choice of normal states $\varphi_i$ on $\B(H_i)$.
\item $\Sc^*_\tau=\sqrt2$ for every normal state $\tau$ on $\B(H)$ satisfying
\[
\tau\Big(\prod_{i=1}^hT_i\Big)=\prod_{i=1}^h\tau(T_i),\qquad T_i\in\M_{A_i}.
\]
\end{enumerate}
Regardless of whether (i)--(iii) hold, every normal source-product state $\tau=\bigotimes_i\varphi_i$ obeys
\begin{equation}\label{eq:starbound}
\Sc^*_\tau\le2^{(h-1)/(2h)}\min_{1\le i\le h}\beta_{\varphi_i}(\M_i,\M_i')^{1/h}.
\end{equation}
\end{theorem}

\begin{proof}
Each selected leaf is supported on one source. Apply Theorem~\ref{thm:ssbound} with $\N_i=\M_i$, $\N_i^c=\M_i'$, and no remaining source block to obtain \eqref{eq:starbound}.

Suppose (ii). Fix $i$ and an arbitrary normal $\varphi_i$; choose arbitrary normal states on the other sources. Equation \eqref{eq:starbound} and maximality give
\[
2^{h/2}\le2^{(h-1)/2}\beta_{\varphi_i}(\M_i,\M_i').
\]
Hence $\beta_{\varphi_i}(\M_i,\M_i')=\sqrt2$ for every normal $\varphi_i$. The source representation is standard by hypothesis, so Theorem~\ref{thm:SWnormal} proves (i).

Assume (i). On every source use Lemma~\ref{lem:bellpairs}. Set $A_{i,0}^{(k)}=(Z_{i,k}+X_{i,k})/\sqrt2$, $A_{i,1}^{(k)}=(Z_{i,k}-X_{i,k})/\sqrt2$, and
\[
B_0^{(k)}=\bigotimes_{i=1}^h\widehat Z_{i,k},\qquad B_1^{(k)}=\bigotimes_{i=1}^h\widehat X_{i,k}.
\]
All hub settings are available in \eqref{eq:star}. The source stabilizers converge strongly to identities; their tensor products do so as well. Consequently, for every normal global state,
\[
I_\tau^{(k)},J_\tau^{(k)}\longrightarrow2^{-h/2},\qquad \Sc_\tau^{(k)}\longrightarrow\sqrt2 .
\]
For a compatible state, the upper bound is $\sqrt2$, proving (iii). It is direct that (iii) implies (ii). We complete the proof.
\end{proof}

We next leave the FCP-CAM and quantify restricted hub access in the SS-CAM, for normal source-product states. Let $T\subseteq\{1,\dots,h\}$, $r=|T|$. Consider the same leaves and source spaces, but allow a hub algebra
\begin{equation}\label{eq:restrictedhub}
\D\subseteq\Big(\bigotimes_{i\in T}\M_i'\Big)\otimes I_{\{1,\dots,h\}\setminus T}.
\end{equation}
Thus the hub has no non-scalar access to the other source factors.

In star networks with restricted hub of SS-CAM, we have the following statements hold.

\begin{theorem}\label{thm:restricted}
Fix $h\ge2$, nonzero separable source spaces $H_i$, and von Neumann algebras $\M_i\subseteq\B(H_i)$. On $H=\bigotimes_iH_i$, let the leaf algebras be $\M_{A_i}=\M_i\otimes I_{\ne i}$. Fix $T\subseteq\{1,\dots,h\}$, write $r=|T|$, and let the hub algebra be a fixed von Neumann algebra
\[
\D\subseteq\Big(\bigotimes_{i\in T}\M_i'\Big)\otimes I_{T^c}.
\]
An empty tensor product means $\C$. For each normal product state $\tau=\bigotimes_i\varphi_i$, with $\varphi_i$ normal on $\B(H_i)$, the optimization over self-adjoint contractions satisfies
\begin{equation}\label{eq:restrictedbound}
1\le\Sc^*_\tau\le2^{r/(2h)}.
\end{equation}
If $\D$ equals the displayed upper algebra and, for each $i\in T$, $\M_i$ is a strongly stable factor with a cyclic and separating vector on $H_i$, then
\begin{equation}\label{eq:restrictedvalue}
\Sc^*_\tau=2^{r/(2h)}\qquad\text{for every normal source-product state }\tau.
\end{equation}
\end{theorem}

\begin{proof}
Write $\tau_T=\bigotimes_{i\in T}\varphi_i$. For the accessible indices put $\alpha_i=\varphi_i(F_i^2)$, $\gamma_i=\varphi_i(G_i^2)$. For inaccessible indices put $a_i=|\varphi_i(F_i)|$, $b_i=|\varphi_i(G_i)|$. For real $u,v$, $|(u+v)/2|+|(u-v)/2|=\max\{|u|,|v|\}$. Applying this identity to $u=\varphi_i(A_{i,0})$ and $v=\varphi_i(A_{i,1})$ gives $a_i+b_i\le1$; also $\alpha_i+\gamma_i\le1$. Since the hub acts trivially on all inaccessible factors,
\[
|I_\tau|=\Big|\tau_T\Big(B_0\prod_{i\in T}F_i\Big)\Big|\prod_{i\notin T}a_i\le\prod_{i\in T}\sqrt{\alpha_i}\prod_{i\notin T}a_i .
\]
We used Cauchy--Schwarz on the accessible block and the product state there. Similarly
\[
|J_\tau|\le\prod_{i\in T}\sqrt{\gamma_i}\prod_{i\notin T}b_i .
\]
The two-row H\"older inequality over all $h$ leaves yields
\[
\Sc_\tau\le\prod_{i\in T}(\sqrt{\alpha_i}+\sqrt{\gamma_i})^{1/h}\prod_{i\notin T}(a_i+b_i)^{1/h}\le(\sqrt2)^{r/h}.
\]
This proof also covers $r=0$, with empty accessible products. Identity settings give the lower bound one.

For equality as a supremum, on every accessible source take the Bell-pair sequence and the rotated leaf settings used in Theorem~\ref{thm:star}. The hub takes the products of the corresponding companions. At every inaccessible leaf choose $A_{i,0}=I$, $A_{i,1}=0$, so $F_i=G_i=I/2$. Then
\[
I_\tau^{(k)},J_\tau^{(k)}\longrightarrow(2^{-1/2})^r(2^{-1})^{h-r}=2^{-h+r/2}.
\]
Taking $h$-th roots and adding gives $2(2^{-h+r/2})^{1/h}=2^{r/(2h)}$. These settings are admissible self-adjoint contractions as specified in the definition of the functional. For $r=0$ the same balanced constant settings already give one.
\end{proof}

For III$_1$ factors, we need not the standardness assumption in the FCP-CAM. 

\begin{theorem}[Star networks with type III$_1$ sources, FCP-CAM]\label{thm:III1}
Fix $h\ge2$ and nonzero separable source spaces $H_i$. Let each $\M_i\subseteq\B(H_i)$ be a type III$_1$ factor. On $H=\bigotimes_iH_i$, use the full-port star algebras
\[
\M_{A_i}=\M_i\otimes I_{\ne i},\qquad \M_{A_0}=\bigotimes_i\M_i' .
\]
For any choice of unit vectors $\xi_i\in H_i$, let $\tau=\bigotimes_i\omega_{\xi_i}$ on $\B(H)$. With self-adjoint contractions as measurement settings,
\[
\Sc^*_{\tau,\mathrm{loc}}=\Sc^*_\tau=\sqrt2 .
\]
\end{theorem}

\begin{proof}
By Theorem~\ref{thm:SWvector}, on source $i$ there are admissible settings $F_{i,k},G_{i,k},D_{i,0,k},D_{i,1,k}$ for which, after independent signs of the $D$'s,
\[
x_{i,k}=\omega_{\xi_i}(F_{i,k}D_{i,0,k})\ge0,\qquad z_{i,k}=\omega_{\xi_i}(G_{i,k}D_{i,1,k})\ge0,\qquad x_{i,k}+z_{i,k}\longrightarrow\sqrt2 .
\]
Cauchy--Schwarz gives $x_{i,k}^2\le\omega_{\xi_i}(F_{i,k}^2)$ and $z_{i,k}^2\le\omega_{\xi_i}(G_{i,k}^2)$, hence $x_{i,k}^2+z_{i,k}^2\le1$. It follows that
\[
(x_{i,k}-z_{i,k})^2\le2-(x_{i,k}+z_{i,k})^2\longrightarrow0 .
\]
Thus $x_{i,k},z_{i,k}\to2^{-1/2}$. Choose at the hub $B_y^{(k)}=\bigotimes_iD_{i,y,k}$. Source factorization yields $I_\tau^{(k)}=\prod_ix_{i,k}$ and $J_\tau^{(k)}=\prod_iz_{i,k}$, both tending to $2^{-h/2}$. Thus $\Sc_\tau^{(k)}\to\sqrt2$. The source-product state is leaf-compatible, so Theorem~\ref{thm:general} gives the matching upper bound.
\end{proof}

For the star \eqref{eq:star}--\eqref{eq:starfunctional}, we can also discuss the range of its network correlation functional. We work in the SS-CAM, and in the FCP-CAM where the full port is stated. We use the analogous operators
\begin{equation}\label{eq:starPQ}
P_a=B_0\prod_{i=1}^hF_i,\qquad Q_a=B_1\prod_{i=1}^hG_i,\qquad C_a=P_a+Q_a ,
\end{equation}
and the classes $\mathcal{NS}$ (normal states on $\B(H)$), $\mathcal{SP}$ (normal source-product states), and $\mathcal{LC}$ (normal leaf-compatible states). Throughout this subsection the leaves are $\M_{A_i}=\M_i\otimes I_{\ne i}$ with von Neumann algebras $\M_i\subseteq\B(H_i)$, and the hub is a von Neumann algebra $\D\subseteq\bigotimes_i\M_i'$ (full port: $\D=\bigotimes_i\M_i'$). 

\begin{proposition}\label{prop:starrange}
Fix the independence number $h\ge2$.
\begin{enumerate}[label=(\roman*)]
\item $|\Sc^*_\tau-\Sc^*_\sigma|\le2\|\tau-\sigma\|^{1/h}$ for all states. Hence $\mathrm{ran}_{\mathcal{NS}}(\Sc^*)$ is an interval contained in $[1,2^{1-1/h}]$, and $\mathrm{ran}_{\mathcal{SP}}(\Sc^*)$ is an interval contained in $[1,\sqrt2]$.
\item For $h\ge3$ the value $2^{1-1/h}>\sqrt2$ can be reached by normal states that are not leaf-compatible. In the full-port qubit star, a standard FCP-CAM ($H_i=\C^2\otimes\C^2$, $\M_i=M_2(\C)\otimes I$), take
\[
\rho=\tfrac12\bigotimes_i|00\rangle\langle00|+\tfrac12\bigotimes_i|10\rangle\langle10|,
\]
with $A_{i,0}=I$, $A_{i,1}=Z_i$ at the leaves and $B_0=B_1=I$. This gives $I=J=\frac12$ and $\Sc_\rho=2^{1-1/h}$. Thus the compatibility hypothesis in Theorem~\ref{thm:star}(iii) cannot be dropped when $h\ge3$. For the entanglement swapping ($h=2$) both bounds equal $\sqrt2$.

\item Let $\tau$ be leaf-compatible and $R\subseteq\{1,\dots,h\}$ with $|R|=k$. Suppose that either every $\M_i$ with $i\in R$ is abelian, or $\tau$ factorizes between $\bigvee_{i\in R}\M_{A_i}$ and the join of the hub and the remaining leaves. Then $\Sc^*_\tau\le2^{(h-k)/(2h)}$. In the first case it suffices, for a single setting, that $[A_{i,0},A_{i,1}]=0$ for all $i\in R$. The bound is sharp by Theorem~\ref{thm:restricted} with $r=h-k$.

\item For a normal source-product state $\tau=\bigotimes_i\varphi_i$ with $\beta_{\varphi_j}(\M_j,\M_j')=1$ for some $j$ (for example $\M_j$ abelian, or a type~I factor with $\varphi_j$ a product vector state), $\Sc^*_\tau\le2^{(h-1)/(2h)}$.
\end{enumerate}
\end{proposition}

\begin{proof}
(i) The estimate is \eqref{eq:holdercont}, and the ranges are intervals by the argument of Theorem~\ref{prop:chainrange}(i). Source-product states are leaf-compatible. (ii) is from a direct computation: $F_i=|0\rangle\langle0|_i$, $G_i=|1\rangle\langle1|_i$ on the leaf qubits.

(iii) First suppose every $i\in R$ has commuting settings. Put $F_R=\prod_{i\in R}F_i$ and $K=\prod_{i\notin R}F_i$, and let $U_R$ be the sign of $F_R$. Then $B_0\prod_iF_i=|F_R|^{1/2}(U_RB_0)|F_R|^{1/2}K$. Cauchy--Schwarz and leaf-compatibility give
\[
|I_\tau|\le\prod_{i\in R}\tau(|F_i|)\prod_{i\notin R}\tau(F_i^2)^{1/2},
\]
and similarly for $J_\tau$. The two-row H\"older inequality \eqref{eq:holder}, with $\tau(|F_i|)+\tau(|G_i|)\le1$ and $\sqrt{\tau(F_i^2)}+\sqrt{\tau(G_i^2)}\le\sqrt2$, gives the bound. In the factorization case, $I_\tau=\prod_{i\in R}\tau(F_i)\cdot\tau(B_0K)$ with $|\tau(B_0K)|\le\prod_{i\notin R}\tau(F_i^2)^{1/2}$ and $|\tau(F_i)|+|\tau(G_i)|\le1$, and the same H\"older step applies.

(iv) is from \eqref{eq:starbound}, which by Theorem~\ref{thm:ssbound} holds for arbitrary $\M_i$ and every hub $\D\subseteq\bigotimes_i\M_i'$.
\end{proof}

\begin{theorem}\label{thm:starconv}
Fix $h\ge2$, separable $H_i$, von Neumann algebras $\M_i\subseteq\B(H_i)$, and a hub $\D\subseteq\bigotimes_i\M_i'$.
\begin{enumerate}[label=(\alph*)]
\item (SS-CAM) Suppose there are settings $a_k$ with $P_{a_k}\to pI$ and $Q_{a_k}\to qI$ weakly, and put $s=|p|^{1/h}+|q|^{1/h}$. Then:
\begin{itemize}
\item $\Sc^*_\tau\ge s$ for every normal state $\tau$ on $\B(H)$, and $s\le\sqrt2$.
\item For every $i$ and every normal $\varphi_i$ on $\B(H_i)$, $\beta_{\varphi_i}(\M_i,\M_i')\ge2^{-(h-1)/2}s^h$.
\item If $s>2^{(h-1)/(2h)}$, no $\M_i$ is abelian or a type~I factor, and none admits a normal product state on $\M_i\vee\M_i'$.
\item If $s=\sqrt2$ and every $\M_i$ is a factor with a cyclic and separating vector, every $\M_i$ is strongly stable.
\end{itemize}
The threshold $2^{(h-1)/(2h)}$ is sharp (Theorem~\ref{thm:mixedstar} with $r=h-1$).
\item (SS-CAM with restricted hub) If $\D\subseteq(\bigotimes_{i\in T}\M_i')\otimes I_{T^c}$ with $|T|=r$, then every value $s$ as in (a) satisfies $s\le2^{r/(2h)}$. Equivalently, the hub must have access to at least $r\ge2h\log_2s$ sources. Equality is attained by the strongly convergent sequence in the proof of Theorem~\ref{thm:restricted}, which satisfies $P_{a_k},Q_{a_k}\sconv2^{-h+r/2}I$.
\item (Standard FCP-CAM) Let $\D=\bigotimes_i\M_i'$ and let every $\M_i$ be a factor with a cyclic and separating vector. The following are equivalent:
\begin{enumerate}[label=(\arabic*)]
\item every $\M_i$ is strongly stable;
\item $\Sc^*_\tau=\sqrt2$ for every $\tau\in\mathcal{SP}$;
\item $\Sc^*_\tau=\sqrt2$ for every $\tau\in\mathcal{LC}$;
\item there are settings with $P_{a_k},Q_{a_k}\sconv2^{-h/2}I$;
\item there are settings with $P_{a_k}\to pI$, $Q_{a_k}\to qI$ weakly and $|p|^{1/h}+|q|^{1/h}=\sqrt2$.
\end{enumerate}
Under these conditions $\mathrm{ran}_{\mathcal{SP}}(\Sc^*)=\mathrm{ran}_{\mathcal{LC}}(\Sc^*)=\{\sqrt2\}$ and $\mathrm{ran}_{\mathcal{NS}}(\Sc^*)\subseteq[\sqrt2,2^{1-1/h}]$.
\item (SS-CAM) If a faithful normal state $\rho$ on $\B(H)$ satisfies $\Sc^*_\rho=2^{1-1/h}$, then there are settings $a_k$ such that $C_{a_k}\sconv I$ and $\rho(P_{a_k}),\rho(Q_{a_k})\to\frac12$.
\end{enumerate}
\end{theorem}

\begin{proof}
(a) Weak convergence on bounded sets is $\sigma$-weak, so $\tau(P_{a_k})\to p$ and $\tau(Q_{a_k})\to q$ for normal $\tau$, giving $\Sc^*_\tau\ge s$. Source-product states are leaf-compatible, so Theorem~\ref{thm:general}(ii) gives $s\le\sqrt2$. For the second bullet, complete $\varphi_i$ to a normal source-product state and use \eqref{eq:starbound}:
\[
s\le2^{(h-1)/(2h)}\beta_{\varphi_i}(\M_i,\M_i')^{1/h}.
\]
The remaining bullets follow as in Theorem~\ref{thm:chainconv}(c), with Theorem~\ref{thm:SWnormal} for the last one.

(b) For a normal source-product state, (a) and \eqref{eq:restrictedbound} give $s\le\Sc^*_\tau\le2^{r/(2h)}$. In the construction of Theorem~\ref{thm:restricted}, $F_i=Z_{i,k}/\sqrt2$ for $i\in T$ and $F_i=I/2$ for $i\notin T$, so $P_{a_k}=2^{-(h-r)}2^{-r/2}\prod_{i\in T}Z_{i,k}\widehat Z_{i,k}\sconv2^{-h+r/2}I$, and likewise for $Q_{a_k}$.

(c) (1)$\Rightarrow$(4): in the proof of Theorem~\ref{thm:star}, $P_{a_k}=2^{-h/2}\prod_iZ_{i,k}\widehat Z_{i,k}\sconv2^{-h/2}I$, and likewise for $Q_{a_k}$. (4)$\Rightarrow$(5) is trivial. (5)$\Rightarrow$(3) follows from (a) and the compatible bound $\sqrt2$. (3)$\Rightarrow$(2) holds because source-product states are leaf-compatible. (2)$\Rightarrow$(1) is Theorem~\ref{thm:star}. The range statements follow from (4), (a) and Theorem~\ref{thm:general}(i).

(d) By the proof of Theorem~\ref{thm:general}(i), $|\sigma(P_a)|+|\sigma(Q_a)|\le1$ for all states, so $\|C_a\|\le1$. Equality in $\Sc_\rho\le2((|I|+|J|)/2)^{1/h}\le2^{1-1/h}$ forces $\rho(P_{a_k}),\rho(Q_{a_k})\to\frac12$ for sign-normalized optimizing settings. The faithful-state argument of Theorem~\ref{thm:chainconv}(b) then gives $C_{a_k}\sconv I$.
\end{proof}

The next result realizes every quantized lower endpoint $2^{r/(2h)}$ with full hub access, that is, within the FCP-CAM.

\begin{theorem}\label{thm:mixedstar}
Fix $h\ge2$ and $T\subseteq\{1,\dots,h\}$ with $r=|T|$. For $i\in T$ let $\M_i\subseteq\B(H_i)$ be a strongly stable factor with a cyclic and separating vector. For $i\notin T$ let $H_i=K_i\otimes K_i'$ with $\dim K_i,\dim K_i'\ge2$ and $\M_i=\B(K_i)\otimes I$, a type~I factor with $\M_i'=I\otimes\B(K_i')$. Use the full-port star $\D=\bigotimes_i\M_i'$. Then:
\begin{enumerate}[label=(\roman*)]
\item There is one sequence of settings with $P_{a_k},Q_{a_k}\sconv2^{-h+r/2}I$. Hence $\Sc^*_\tau\ge2^{r/(2h)}$ for every normal state $\tau$ on $\B(H)$.
\item If $\tau=\bigotimes_i\varphi_i$ is a normal source-product state with $\varphi_i=\omega_{\xi_i\otimes\eta_i}$ a product vector state for every $i\notin T$, then $\Sc^*_\tau=2^{r/(2h)}$.
\item $\mathrm{ran}_{\mathcal{SP}}(\Sc^*)=[2^{r/(2h)},\sqrt2]$ and $\mathrm{ran}_{\mathcal{LC}}(\Sc^*)\subseteq[2^{r/(2h)},\sqrt2]$. For $h=2$, also $\mathrm{ran}_{\mathcal{NS}}(\Sc^*)=[2^{1/4},\sqrt2]$ when $r=1$.
\end{enumerate}
For $r=h$ this is the constant value $\sqrt2$ of Theorem~\ref{thm:star}; for $r=0$ the range is $[1,\sqrt2]$.
\end{theorem}

\begin{proof}
(i) For $i\in T$ use Lemma~\ref{lem:bellpairs} and the rotated settings $(Z_{i,k}\pm X_{i,k})/\sqrt2$. For $i\notin T$ use $A_{i,0}=I$, $A_{i,1}=0$. At the hub take $B_0=\bigotimes_{i\in T}\widehat Z_{i,k}\otimes I$ and $B_1=\bigotimes_{i\in T}\widehat X_{i,k}\otimes I$. As in Theorem~\ref{thm:starconv}(b), $P_{a_k},Q_{a_k}\sconv2^{-h+r/2}I$, and (a) of that theorem gives the lower bound $2\cdot(2^{-h+r/2})^{1/h}=2^{r/(2h)}$.

(ii) Write $\tau=(\bigotimes_{i\notin T}\omega_{\xi_i})\otimes\sigma$. Here $\omega_{\xi_i}$ acts on $K_i$, and $\sigma=(\bigotimes_{i\notin T}\omega_{\eta_i})\otimes(\bigotimes_{i\in T}\varphi_i)$ acts on the remaining factors. For $i\notin T$, $F_i$ acts on $K_i$ alone, while the hub and the other leaves act on the remaining factors. Hence
\[
|I_\tau|=\prod_{i\notin T}|\omega_{\xi_i}(F_i)|\cdot\Big|\sigma\Big(B_0\prod_{i\in T}F_i\Big)\Big|\le\prod_{i\notin T}a_i\prod_{i\in T}\alpha_i^{1/2},
\]
with $a_i=|\omega_{\xi_i}(F_i)|$ and $\alpha_i=\varphi_i(F_i^2)$; similarly for $J_\tau$. As in the proof of Theorem~\ref{thm:restricted}, $a_i+b_i\le1$, and the two-row H\"older inequality gives $\Sc_\tau\le2^{r/(2h)}$. Equality follows from (i).

(iii) The range over $\mathcal{SP}$ is an interval. Its lower endpoint $2^{r/(2h)}$ is a lower bound by (i) and is attained by (ii). For the upper endpoint, choose for $i\notin T$ two-dimensional subspaces of $K_i$ and $K_i'$, a Bell vector in their tensor product, and Pauli operators on these subspaces extended by $0$. These are admissible self-adjoint contractions whose Bell stabilizers have expectation $1$. Combined with the sequences of Lemma~\ref{lem:bellpairs} for $i\in T$, they give $I,J\to2^{-h/2}$, hence the value $\sqrt2$. Leaf-compatible states obey the same bounds. For $h=2$ the bound $\sqrt2$ holds for all states, which gives the last claim.
\end{proof}

\section{General networks}\label{sec:general}
We now discuss the general network functional \eqref{eq:FG}--\eqref{eq:Sfunctional}, first in the IC-CAM, then in the SS-CAM, and finally in the standard FCP-CAM.

\subsection{IC-CAM bounds}
We use the elementary two-row H\"older inequality
\begin{equation}\label{eq:holder}
\prod_{j=1}^ha_j^{1/h}+\prod_{j=1}^hb_j^{1/h}\le\prod_{j=1}^h(a_j+b_j)^{1/h}\qquad(a_j,b_j\ge0).
\end{equation}
If a column sum vanishes, the claim is immediate. Otherwise divide by the product of the column sums, put $u_j=a_j/(a_j+b_j)$, and apply the arithmetic--geometric mean inequality to the $u_j$ and $1-u_j$ separately.

\begin{theorem}\label{thm:general}
Fix finite network incidence data, a nonempty independent set $S$ with $h=|S|$, and pairwise commuting von Neumann party algebras on $H$. Use the self-adjoint-contraction functional \eqref{eq:Sfunctional}. Then:
\begin{enumerate}[label=(\roman*)]
\item  For every state $\tau$ on the generated algebra and every admissible aggregate setting,
\[
\Sc_\tau\le\begin{cases}\sqrt2,&h=1,\\ 2^{1-1/h},&h\ge2.\end{cases}
\]
\item If $\tau$ is $S$-compatible, then $\Sc_\tau\le\sqrt2$ for every $h\ge1$ \cite[Theorem~3.1]{YHH}.
\end{enumerate}
The bounds in (i) and (ii) are sharp.
\end{theorem}

Part (ii) is quoted from \cite{YHH}. We prove (i), which does not require compatibility, and the sharpness of both bounds.

\begin{proof}
For (i), put $\alpha_v=\tau(F_v^2)$, $\gamma_v=\tau(G_v^2)$. Then $\alpha_v+\gamma_v\le1$. Suppose $h\ge2$ and choose distinct $u,u'\in S$. In the GNS representation of $\tau$, with cyclic vector $\Omega$, the operator $C=B_0\prod_{v\in S\setminus\{u,u'\}}F_v$ is a contraction, so
\[
|I_\tau|=|\langle F_u\Omega,CF_{u'}\Omega\rangle|\le\sqrt{\alpha_u\alpha_{u'}} .
\]
Similarly $|J_\tau|\le\sqrt{\gamma_u\gamma_{u'}}$. Cauchy--Schwarz in $\mathbb{R}^2$ yields
\[
|I_\tau|+|J_\tau|\le\sqrt{(\alpha_u+\gamma_u)(\alpha_{u'}+\gamma_{u'})}\le1 .
\]
Concavity now gives
\begin{equation}\label{eq:concavity}
\Sc_\tau\le2\Big(\frac{|I_\tau|+|J_\tau|}{2}\Big)^{1/h}\le2^{1-1/h}.
\end{equation}
For $h=1$, sign changes of $B_0,B_1$ and \eqref{eq:chshbounds} give the bound $\sqrt2$.

For (ii) with $h\ge2$ see \cite[Theorem~3.1]{YHH} and Remark~\ref{rem:YHH}. The case $h=1$ is contained in (i). Taking $A_{v,0}=A_{v,1}=I$ and all unselected observables equal to $I$ gives $I=1$, $J=0$, so $\Sc^*_\tau\ge1$ always.

For $h\ge2$, take $h$ qubits at the selected parties, with $A_{v,0}=I$, $A_{v,1}=Z_v$. Then $F_v=|0\rangle\langle0|_v$ and $G_v=|1\rangle\langle1|_v$. Use a scalar algebra and $B_0=B_1=I$. The normal state
\[
\rho=\tfrac12|0^h\rangle\langle0^h|+\tfrac12|1^h\rangle\langle1^h|
\]
gives $I=J=1/2$, hence $\Sc=2^{1-1/h}$. This state is not $S$-compatible, since $\rho(F_uF_{u'})=1/2\ne1/4=\rho(F_u)\rho(F_{u'})$. In particular, the unrestricted bound exceeds $\sqrt2$ for $h>2$ and is sharp for $h\ge2$.

To prove sharpness of the compatible quantum bound, take $h$ independent Bell pairs in $\Phi=(|00\rangle+|11\rangle)/\sqrt2$. Give one qubit of pair $v$ to selected party $v$ and the other to a common hub. With Pauli matrices $Z,X$, choose
\[
A_{v,0}=(Z_v+X_v)/\sqrt2,\quad A_{v,1}=(Z_v-X_v)/\sqrt2,\qquad B_0=\bigotimes_v\widehat Z_v,\quad B_1=\bigotimes_v\widehat X_v .
\]
This source-product state is $S$-compatible. Since both Bell stabilizers have expectation one, $I=J=2^{-h/2}$ and $\Sc=\sqrt2$. This also establishes unrestricted sharpness when $h=1$.
\end{proof}

\begin{proposition}[ {\cite[Theorem~3.2, Corollary~3.4]{YHH}}]\label{prop:abelian}
Fix an IC-CAM configuration and a nonempty independent set $S$. Let $\tau$ be an $S$-compatible state on the generated algebra. For any admissible setting of self-adjoint contractions, if
\[
[A_{v,0},A_{v,1}]=0\qquad(v\in S),
\]
then $\Sc_\tau\le1$. In particular, if every selected party algebra $\M_{A_v}$ is abelian, then
\[
\Sc^*_{\tau,\mathrm{loc}}=\Sc^*_\tau=1 .
\]
\end{proposition}

In \cite{YHH} the selected algebras are assumed to be abelian. The version for commuting settings follows by replacing each $\M_{A_v}$, $v\in S$, with the abelian von Neumann algebra generated by $A_{v,0}$ and $A_{v,1}$. For $h=1$ the bound is the elementary estimate $|\tau(F_vB_0)|+|\tau(G_vB_1)|\le\tau(|F_v|+|G_v|)\le1$.

\subsection{SS-CAM bound estimate}
For $v\in S$, identify the supported party algebra with $\N_v\subseteq\B(H_v)$, so that $\M_{A_v}=\N_v\otimes I$ on the global space. Write $\N_v^c=\N_v'\cap\B(H_v)$ for its commutant on its own support space.

\begin{theorem}\label{thm:ssbound}
Fix a finite SS-CAM configuration on $H=\bigotimes_{e\in E}H_e$ and a nonempty independent set $S$, with $h=|S|$. Put
\[
H_v=\bigotimes_{e\in E(v)}H_e,\qquad H_0=\bigotimes_{e\notin\bigcup_{v\in S}E(v)}H_e .
\]
After reordering tensor factors, $H=(\bigotimes_{v\in S}H_v)\otimes H_0$. Write $\M_{A_v}=\N_v\otimes I$ with $\N_v\subseteq\B(H_v)$, and let $\N_v^c$ be its commutant in $\B(H_v)$. Let
\[
\tau=\Big(\bigotimes_{v\in S}\varphi_v\Big)\otimes\varphi_0,
\]
where $\varphi_v$ is a normal state on $\B(H_v)$ and $\varphi_0$ is a normal state on $\B(H_0)$. For the self-adjoint-contraction optimizations,
\begin{equation}\label{eq:ssbound}
\Sc^*_{\tau,\mathrm{loc}}\le\Sc^*_\tau\le2^{(h-1)/(2h)}\min_{v\in S}\beta_{\varphi_v}(\N_v,\N_v^c)^{1/h}.
\end{equation}
\end{theorem}

For $h=1$, the estimate reads $\Sc^*_\tau\le\beta_{\varphi_v}(\N_v,\N_v^c)$. In the proof below the products over $S\setminus\{v\}$ are identities, so the same argument covers this case.

\begin{proof}
Fix $v$. Write $\tau=\varphi_v\otimes\psi_v$ relative to $H=H_v\otimes H_{\bar v}$, where $\psi_v=(\bigotimes_{u\ne v}\varphi_u)\otimes\varphi_0$. The normal unital completely positive slice map
\[
E_v=\mathrm{id}_{\B(H_v)}\vt\psi_v
\]
takes $\B(H)$ to $\B(H_v)$. After embedding its range as $\B(H_v)\otimes I$, it is a normal conditional expectation. It is $\N_v$-bimodular. Therefore, if $Y$ commutes with $\N_v\otimes I$, then $E_v(Y)\in\N_v^c$.

Let
\[
K_0=\prod_{u\in S\setminus\{v\}}F_u,\qquad K_1=\prod_{u\in S\setminus\{v\}}G_u,\qquad Y_y=B_yK_y,\qquad T_y=E_v(Y_y).
\]
All $Y_y$ are self-adjoint contractions commuting with $\N_v\otimes I$, so $T_y=T_y^*\in\N_v^c$. Bimodularity and the product state give
\[
I_\tau=\varphi_v(F_vT_0),\qquad J_\tau=\varphi_v(G_vT_1).
\]
Put $\alpha_u=\varphi_u(F_u^2)$, $\gamma_u=\varphi_u(G_u^2)$. We claim
\[
\|T_0\|\le c_0:=\prod_{u\ne v}\alpha_u^{1/2},\qquad \|T_1\|\le c_1:=\prod_{u\ne v}\gamma_u^{1/2}.
\]
Indeed, for a unit vector $\xi\in H_v$, use the state $\sigma_\xi=\omega_\xi\otimes\psi_v$, not the fixed state $\tau$. By the definition of the slice map and the Cauchy--Schwarz inequality,
\[
|\langle\xi,T_0\xi\rangle|^2=|\sigma_\xi(B_0K_0)|^2\le\sigma_\xi(B_0^2)\sigma_\xi(K_0^2)\le\prod_{u\ne v}\alpha_u .
\]
Here $K_0$ acts only on the other support blocks, so its second moment does not depend on $\xi$. Self-adjointness of $T_0$ proves its norm bound; the argument for $T_1$ is identical.

Write $T_y=c_yD_y$ with $D_y=D_y^*\in\N_v^c$, $\|D_y\|\le1$. If $c_y=0$, then $T_y=0$, and take $D_y=0$. Put $x=|\varphi_v(F_vD_0)|$, $z=|\varphi_v(G_vD_1)|$. Independent sign changes in \eqref{eq:chsh} imply $x+z\le\beta_{\varphi_v}(\N_v,\N_v^c)$. Thus, by \eqref{eq:holder},
\begin{align*}
\Sc_\tau&=x^{1/h}\prod_{u\ne v}\alpha_u^{1/(2h)}+z^{1/h}\prod_{u\ne v}\gamma_u^{1/(2h)}\\
&\le(x+z)^{1/h}\prod_{u\ne v}(\sqrt{\alpha_u}+\sqrt{\gamma_u})^{1/h}\\
&\le\beta_{\varphi_v}(\N_v,\N_v^c)^{1/h}2^{(h-1)/(2h)}.
\end{align*}
We complete the proof.
\end{proof}

\begin{corollary}\label{cor:necessary}
Fix the SS-CAM configuration, the independent set $S$, and the support decomposition of Theorem~\ref{thm:ssbound}. Fix one normal state $\varphi_0$ on $\B(H_0)$. Suppose that
\[
\Sc^*_{(\bigotimes_{v\in S}\varphi_v)\otimes\varphi_0}=\sqrt2
\]
for every independent choice of normal states $\varphi_v$ on $\B(H_v)$. Then, for every $v\in S$ and every such $\varphi_v$,
\[
\beta_{\varphi_v}(\N_v,\N_v^c)=\sqrt2 .
\]
The same conclusion holds if the hypothesis uses $\Sc^*_{\tau,\mathrm{loc}}$ instead of $\Sc^*_\tau$. Moreover, if each $\N_v$ is a factor with a cyclic and separating vector on $H_v$, then it is strongly stable.
\end{corollary}

\begin{proof}
In the fully local version, every state under consideration is $S$-compatible. Theorem~\ref{thm:general} therefore gives
\[
\sqrt2=\Sc^*_{\tau,\mathrm{loc}}\le\Sc^*_\tau\le\sqrt2 .
\]
Thus it suffices to prove the aggregate version. Fix one marginal $\varphi_v$ and choose arbitrary normal states on the other blocks. Raising \eqref{eq:ssbound} to the $h$-th power gives
\[
2^{h/2}\le2^{(h-1)/2}\beta_{\varphi_v}(\N_v,\N_v^c),
\]
hence $\beta_{\varphi_v}\ge\sqrt2$. Equation \eqref{eq:chshbounds} gives equality.

Under the additional factor and standardness assumptions, Theorem~\ref{thm:SWnormal} gives strong stability of each $\N_v$.
\end{proof}

We briefly return to the IC-CAM level. Without a support-block assumption, the admissible products of the other parties' observables still belong to the global commutant $\M_{A_v}'$. Optimizing over this larger algebra therefore gives an upper bound. This does not mean that every element of the global commutant is an available network measurement.

\begin{proposition}[IC-CAM algebras, arbitrary states]\label{prop:globalcommutant}
Let $\{\M_{A_v}:v\in V\}$ be a finite family of pairwise commuting von Neumann algebras on $H$. Fix a nonempty selected set $S\subseteq V$, put $h=|S|$, and define the two optimizations by \eqref{eq:Sfunctional} and the local convention. For every state $\tau$ on $\B(H)$,
\begin{equation}\label{eq:globalcommutant}
\Sc^*_{\tau,\mathrm{loc}}\le\Sc^*_\tau\le2^{1-1/h}\min_{v\in S}\beta_\tau(\M_{A_v},\M_{A_v}')^{1/h}.
\end{equation}
\end{proposition}

\begin{proof}
For $v\in S$, set
\[
Y_0=B_0\prod_{u\ne v}F_u,\qquad Y_1=B_1\prod_{u\ne v}G_u .
\]
They are self-adjoint contractions in the global commutant $\M_{A_v}'$. Therefore
\[
|I_\tau|+|J_\tau|\le\beta_\tau(\M_{A_v},\M_{A_v}').
\]
For $p,q\ge0$, concavity gives $p^{1/h}+q^{1/h}\le2^{1-1/h}(p+q)^{1/h}$. Taking the supremum proves the result, including $h=1$.
\end{proof}

Next we give sufficient conditions for maximal violation in all normal states. The first uses only the party algebras of an IC-CAM. The second is its sourcewise form in the SS-CAM.

\begin{theorem}[IC-CAM algebras, arbitrary normal states]\label{thm:located}
Let $\{\M_{A_v}:v\in V\}$ be a finite family of pairwise commuting von Neumann algebras on a nonzero separable Hilbert space $H$. Fix $\varnothing\ne S\subsetneq V$, put $h=|S|$, and fix a map $w:S\to V\setminus S$. For each $v\in S$, suppose there are sequences
\[
Z_{v,k},X_{v,k}\in\M_{A_v},\qquad \widehat Z_{v,k},\widehat X_{v,k}\in\M_{A_{w(v)}},\qquad k\in\mathbb N,
\]
of self-adjoint unitaries such that:
\begin{enumerate}[label=(\roman*)]
\item For every $v,k$,
\[
Z_{v,k}X_{v,k}=-X_{v,k}Z_{v,k},\qquad \widehat Z_{v,k}\widehat X_{v,k}=-\widehat X_{v,k}\widehat Z_{v,k}.
\]
\item For each fixed $k$, the von Neumann algebras generated by the four operators belonging to distinct $v$ commute.
\item For every $v$, on the global space $H$,
\[
Z_{v,k}\widehat Z_{v,k}\sconv I,\qquad X_{v,k}\widehat X_{v,k}\sconv I .
\]
\end{enumerate}
One sequence of fully local settings, independent of the state, then satisfies $\Sc_\tau^{(k)}\to\sqrt2$ for every normal state $\tau$ on $\B(H)$. Hence
\[
\sqrt2\le\Sc^*_{\tau,\mathrm{loc}}\le\Sc^*_\tau .
\]
Both optimized values equal $\sqrt2$ if $\tau(\prod_{v\in S}T_v)=\prod_{v\in S}\tau(T_v)$ for all $T_v\in\M_{A_v}$, or if $h=1,2$.
\end{theorem}

\begin{proof}
For each $k$, choose
\[
A_{v,0}^{(k)}=\frac{Z_{v,k}+X_{v,k}}{\sqrt2},\qquad A_{v,1}^{(k)}=\frac{Z_{v,k}-X_{v,k}}{\sqrt2}.
\]
Anticommutation makes these self-adjoint unitaries. For $w\notin S$, choose
\[
B_{w,0}^{(k)}=\prod_{v:w(v)=w}\widehat Z_{v,k},\qquad B_{w,1}^{(k)}=\prod_{v:w(v)=w}\widehat X_{v,k},
\]
using $I$ for empty products. Assumption (ii) makes these self-adjoint unitaries in the correct party algebra. Take $B_y^{(k)}=\prod_{w\notin S}B_{w,y}^{(k)}$. Then
\[
I_\tau^{(k)}=2^{-h/2}\tau\Big(\prod_{v\in S}Z_{v,k}\widehat Z_{v,k}\Big),\qquad J_\tau^{(k)}=2^{-h/2}\tau\Big(\prod_{v\in S}X_{v,k}\widehat X_{v,k}\Big).
\]
Since finite products of uniformly bounded strongly convergent operators converge strongly to the product of their limits, both products tend strongly to $I$. Since the normal state $\tau$ is continuous on bounded strongly convergent sequences, $I_\tau^{(k)},J_\tau^{(k)}\to2^{-h/2}$, and $\Sc_\tau^{(k)}\to\sqrt2$. The upper bounds in Theorem~\ref{thm:general} require no source data. For part (i) this is clear from the proof, and for part (ii) it follows from Remark~\ref{rem:YHH}(b).
\end{proof}

In the SS-CAM, the next theorem gives a sourcewise sufficient condition for the fully local placement criterion.

\begin{theorem}\label{thm:placement}
Fix a finite SS-CAM configuration on $H=\bigotimes_{e\in E}H_e$ with nonzero separable source spaces and pairwise commuting party algebras. Let $S$ be a nonempty independent set and put $h=|S|$. For every $v\in S$, choose a source $e(v)\in E(v)$ and a recipient $w(v)\in V(e(v))\setminus S$. Suppose there is a strongly stable factor $\M_{e(v)}\subseteq\B(H_{e(v)})$ with a cyclic and separating vector such that
\begin{equation}\label{eq:placement}
\M_{e(v)}\otimes I_{E\setminus\{e(v)\}}\subseteq\M_{A_v},\qquad \M_{e(v)}'\otimes I_{E\setminus\{e(v)\}}\subseteq\M_{A_{w(v)}}.
\end{equation}
Each commutant is taken on $H_{e(v)}$, with tensor factors reordered as needed. There is one sequence of fully local settings approaching $\sqrt2$ for every normal state on $\B(H)$. Consequently, $\sqrt2\le\Sc^*_{\tau,\mathrm{loc}}\le\Sc^*_\tau$. Both values equal $\sqrt2$ for every normal $S$-compatible state, and for every global normal state when $h=1,2$.
\end{theorem}

\begin{proof}
Independence of $S$ makes the chosen sources $e(v)$ distinct. Apply Lemma~\ref{lem:bellpairs} on each source space and tensor its operators with identities. Operators obtained from distinct sources commute. Bounded strong convergence is preserved by amplification. The containments \eqref{eq:placement} therefore verify all hypotheses of Theorem~\ref{thm:located}. That theorem gives the assertions.
\end{proof}

\subsection{FCP-CAM equivalence}
Throughout this subsection the FCP-CAM configuration is standard. For $v\in S$, the notation $\N_v^c$ denotes the commutant on its support space $H_v$. The optimization in this subsection is the aggregate optimization unless stated otherwise.

\begin{lemma}\label{lem:blockcommutant}
Fix a finite standard FCP-CAM configuration with bipartite sources, and let $S$ be a nonempty independent set. For $v\in S$, put
\[
H_v=\bigotimes_{e\in E(v)}H_e,\qquad \N_v=\bigotimes_{e\in E(v)}\mathcal P_{e,v}.
\]
Then $\N_v$ is a factor admitting a cyclic and separating vector on $H_v$. Writing $\N_v^c$ for its commutant in $\B(H_v)$,
\begin{equation}\label{eq:blockcommutant}
\N_v^c=\bigotimes_{e=\{v,w\}\in E(v)}\mathcal P_{e,w},\qquad \N_v^c\otimes I\subseteq\N_{\Sbar}.
\end{equation}
The inclusion is on the global space, with identity operators on all sources outside $E(v)$. The supports $E(v)$ for distinct $v\in S$ are disjoint. Empty tensor products mean $H_v=\C$ and $\N_v=\C I$.
\end{lemma}

\begin{proof}
Each port $\mathcal P_{e,v}$ is a factor. The center of their finite spatial tensor product is
\[
Z(\N_v)=\bigotimes_{e\in E(v)}Z(\mathcal P_{e,v})=\C I .
\]
Thus $\N_v$ is a factor.

A cyclic and separating vector for $\M_e$ is also cyclic and separating for $\M_e'$. The tensor product of these vectors is cyclic for $\N_v$, because the algebraic tensors of the cyclic subspaces are dense. It is cyclic for the tensor product of the commutants as well, and therefore separating for $\N_v$. The tensor-product commutant formula proves the first equality.

If $e=\{v,w\}$ and $v\in S$, independence forces $w\notin S$. The full algebra at $w$ contains $\mathcal P_{e,w}$ with identities on its other incident sources. Hence the aggregate contains every factor in the displayed tensor product and their von Neumann join. Finally, an edge cannot be incident to two selected vertices, so their source supports are disjoint.
\end{proof}

\begin{theorem}\label{thm:fcp}
Fix a finite standard FCP-CAM configuration with bipartite sources. Fix a nonempty independent set $S$, put $h=|S|$, and use the support decomposition
\[
H=\Big(\bigotimes_{v\in S}H_v\Big)\otimes H_0,\qquad \N_v=\bigotimes_{e\in E(v)}\mathcal P_{e,v}.
\]
Fix one normal state $\varphi_0$ on $\B(H_0)$. Here $\Sc^*_\tau$ is the aggregate supremum: its $B_0,B_1$ range over all self-adjoint contractions in $\N_{\Sbar}$, without a local-product restriction. Then the following are equivalent:
\begin{enumerate}[label=(\roman*)]
\item Every $\N_v$, $v\in S$, is strongly stable.
\item $\Sc^*_\tau=\sqrt2$ for every normal $S$-compatible state $\tau$ on $\B(H)$.
\item $\Sc^*_\tau=\sqrt2$ for every $\tau=(\bigotimes_{v\in S}\varphi_v)\otimes\varphi_0$, where the $\varphi_v$ range independently over all normal states on $\B(H_v)$.
\end{enumerate}
Under these conditions, a common sequence of aggregate settings approaches $\sqrt2$ in every global normal state. Thus $\Sc^*_\tau\ge\sqrt2$ for such states. For $h=1,2$, the optimized value is exactly $\sqrt2$ in every global normal state. 
\end{theorem}

\begin{proof}
Assume (i). Apply Lemma~\ref{lem:bellpairs} to each standard pair $(\N_v,\N_v^c)$ on its support space. Lemma~\ref{lem:blockcommutant} places all companion operators in $\N_{\Sbar}$ after amplification. The selected supports are disjoint, so operators associated with different selected vertices commute. Choose
\[
A_{v,0}^{(k)}=(Z_{v,k}+X_{v,k})/\sqrt2,\quad A_{v,1}^{(k)}=(Z_{v,k}-X_{v,k})/\sqrt2,\qquad B_0^{(k)}=\prod_{v\in S}\widehat Z_{v,k},\quad B_1^{(k)}=\prod_{v\in S}\widehat X_{v,k}.
\]
The resulting correlations are
\[
I_\tau^{(k)}=2^{-h/2}\tau\Big(\prod_{v\in S}Z_{v,k}\widehat Z_{v,k}\Big),\qquad J_\tau^{(k)}=2^{-h/2}\tau\Big(\prod_{v\in S}X_{v,k}\widehat X_{v,k}\Big).
\]
Both products converge strongly to $I$ and remain uniformly bounded. Normality therefore gives $I_\tau^{(k)},J_\tau^{(k)}\to2^{-h/2}$ and $\Sc_\tau^{(k)}\to\sqrt2$ for every global normal state. The compatible upper bound in Theorem~\ref{thm:general} proves (ii). Every state in (iii) is $S$-compatible, so (ii) implies (iii).

Assume (iii). Fix $v\in S$ and an arbitrary normal marginal $\varphi_v$, and choose arbitrary normal marginals on the other selected blocks. Corollary~\ref{cor:necessary}, including $h=1$, gives $\beta_{\varphi_v}(\N_v,\N_v^c)=\sqrt2$. By Lemma~\ref{lem:blockcommutant}, $\N_v$ is a standard factor and $\N_v^c$ is its full commutant on $H_v$. Theorem~\ref{thm:SWnormal} implies that $\N_v$ is strongly stable. This proves (i). For $h=1,2$, the unrestricted upper bound in Theorem~\ref{thm:general} is $\sqrt2$, proving the final assertion.
\end{proof}

Theorem~\ref{thm:fcp} should be compared with \cite[Corollary~4.2]{YHH}. There, maximal violation in a given faithful state is related to copies of $M_2(\C)$ in the selected algebras. Here the maximal value is required in a whole class of normal states, and this forces the stronger property of strong stability.

The companions supplied for an entire block may act jointly on several unselected parties. Thus this equivalence concerns aggregate measurements. The fully local sufficient condition, valid in the SS-CAM, is Theorem~\ref{thm:placement}.

\subsection{Ranges of optimized values}\label{sec:range}

In this subsection the operators are defined for the party algebras of an IC-CAM. Source supports are used only where the SS-CAM is named. For an admissible setting $a=(A_{v,x},B_y)$ as in \eqref{eq:FG}--\eqref{eq:Sfunctional}, with either the aggregate or the local convention, put
\begin{equation}\label{eq:PQ}
P_a=B_0\prod_{v\in S}F_v,\qquad Q_a=B_1\prod_{v\in S}G_v,\qquad C_a=P_a+Q_a .
\end{equation}
Since $B_y$ commutes with every $F_v,G_v$ and operators of distinct parties commute, $P_a,Q_a$ are self-adjoint contractions in $\N$, and $\Sc_\tau(a)=|\tau(P_a)|^{1/h}+|\tau(Q_a)|^{1/h}$. We call $C_a$ the \emph{network Bell operator}; for $h=1$ it is the CHSH operator of \eqref{eq:chsh}. Fix $u\in S$. Replacing $(A_{u,0},A_{u,1})$ by $(A_{u,1},A_{u,0})$ changes $(P_a,Q_a)$ into $(P_a,-Q_a)$, and replacing it by $(-A_{u,1},-A_{u,0})$ gives $(-P_a,Q_a)$. Both replacements are admissible in either convention, so for any fixed state $\tau$ we may assume $\tau(P_a),\tau(Q_a)\ge0$ (sign normalization).

For a class $\mathcal C$ of states write $\mathrm{ran}_{\mathcal C}(\Sc^*)=\{\Sc_\tau^*:\tau\in\mathcal C\}$. We use $\mathcal C=\mathcal{NS}$, the normal states on $\B(H)$, and, in an SS-CAM, $\mathcal C=\mathcal{BP}$, the normal support-block-product states \eqref{eq:blockprod}.

\begin{theorem}\label{prop:range}
The following hold.
\begin{enumerate}[label=(\roman*)]
\item For every state $\tau$, $1\le\Sc_\tau^*\le2^{1-1/h}$ ($h\ge2$) and $1\le\Sc_\tau^*\le\sqrt2$ ($h=1$). If $\tau$ is $S$-compatible, then $1\le\Sc^*_\tau\le\sqrt2$. If all selected algebras $\M_{A_v}$, $v\in S$, are abelian and $\tau$ is $S$-compatible, then $\Sc^*_\tau=1$. Thus $\Sc^*_\tau>1$ for an $S$-compatible $\tau$ certifies that the network correlations cannot be produced with commuting settings at all selected parties.
\item For all states $\tau,\sigma$ on $\B(H)$,
\begin{equation}\label{eq:holdercont}
|\Sc^*_\tau-\Sc^*_\sigma|\le2\,\|\tau-\sigma\|^{1/h}.
\end{equation}
In particular, $\tau\mapsto\Sc^*_\tau$ is norm continuous.
\item $\mathrm{ran}_{\mathcal{NS}}(\Sc^*)$ is an interval whose endpoints $\alpha\le\bar\beta$ depend only on the represented configuration. Moreover,
\[
\bar\beta=\sup_{\tau\in\mathcal{NS}}\Sc^*_\tau=\sup\{\Sc^*_\tau:\tau\ \text{a state on }\B(H)\}.
\]
In an SS-CAM, $\mathrm{ran}_{\mathcal{BP}}(\Sc^*)$ is also an interval, contained in $[1,\sqrt2]$.
\end{enumerate}
\end{theorem}

\begin{proof}
(i) is from Theorem~\ref{thm:general} together with Proposition~\ref{prop:abelian}. For compatible states these are the bounds of \cite[Corollary~3.4]{YHH}.

(ii) This is the continuity estimate of \cite[Corollary~3.4]{YHH}. Its proof does not use compatibility, and in our normalization the constant is $2$, because $\|P_a\|,\|Q_a\|\le1$ and $|x^{1/h}-y^{1/h}|\le|x-y|^{1/h}$ for $x,y\ge0$.

(iii) The normal state space of $\B(H)$ is convex, hence path connected in norm. Its image under the continuous map of (ii) is connected, hence an interval. For a fixed setting $a$, the map $\tau\mapsto\Sc_\tau(a)$ is weak$^*$ continuous on the state space of $\B(H)$, and normal states are weak$^*$ dense there. Therefore $\sup_{\tau\in\mathcal{NS}}\Sc_\tau(a)=\sup_\tau\Sc_\tau(a)$ over all states. Taking the supremum over $a$ proves the identity for $\bar\beta$. In an SS-CAM, the map $(\varphi_v)_{v\in S},\varphi_0\mapsto(\bigotimes_v\varphi_v)\otimes\varphi_0$ is norm continuous, since $\|\bigotimes_j\varphi_j-\bigotimes_j\psi_j\|\le\sum_j\|\varphi_j-\psi_j\|$. Its domain is a product of convex sets, so $\mathcal{BP}$ is path connected and its image is an interval. By \eqref{eq:implications} and (i), that interval lies in $[1,\sqrt2]$.
\end{proof}

\begin{theorem}\label{prop:kabelian}
In an IC-CAM configuration, let $\tau$ be $S$-compatible, and let $R\subseteq S$ with $|R|=k$. For any admissible setting with $[A_{u,0},A_{u,1}]=0$ for all $u\in R$,
\begin{equation}\label{eq:kabelian}
\Sc_\tau\le2^{(h-k)/(2h)} .
\end{equation}
In particular, if $\M_{A_u}$ is abelian for every $u\in R$, then $1\le\Sc^*_{\tau,\mathrm{loc}}\le\Sc^*_\tau\le2^{(h-k)/(2h)}<\sqrt2$ whenever $k\ge1$. The bound is sharp for every $0\le k\le h$.
\end{theorem}

The cases $k=0$ and $k=h$ are the bounds of \cite[Theorems~3.1 and~3.2]{YHH}. The intermediate cases are not covered there.

\begin{proof}
For $u\in R$, joint functional calculus gives $|F_u|+|G_u|\le I$. Put $F_R=\prod_{u\in R}F_u$, $K=\prod_{v\in S\setminus R}F_v$, and let $U_R$ be the (self-adjoint, contractive) sign of $F_R$. Then $|F_R|=\prod_{u\in R}|F_u|$, and $U_R$, $|F_R|^{1/2}$ belong to the abelian algebra generated by $\{A_{u,x}:u\in R\}$. These operators commute with $B_0$ and $K$. Hence
\[
B_0\prod_{v\in S}F_v=|F_R|^{1/2}\,(U_RB_0)\,|F_R|^{1/2}K .
\]
Since $U_RB_0$ is a contraction, the Cauchy--Schwarz inequality gives
\[
|I_\tau|\le\tau(|F_R|)^{1/2}\,\tau(K|F_R|K)^{1/2}=\tau(|F_R|)^{1/2}\,\tau(|F_R|K^2)^{1/2}.
\]
All factors of $|F_R|K^2$ belong to distinct selected parties. $S$-compatibility therefore yields, with $a_u=\tau(|F_u|)$ and $\alpha_v=\tau(F_v^2)$,
\[
|I_\tau|\le\prod_{u\in R}a_u\prod_{v\in S\setminus R}\alpha_v^{1/2}.
\]
Similarly $|J_\tau|\le\prod_{u\in R}b_u\prod_{v\notin R}\gamma_v^{1/2}$ with $b_u=\tau(|G_u|)$, $\gamma_v=\tau(G_v^2)$. Here $a_u+b_u\le1$ and $\sqrt{\alpha_v}+\sqrt{\gamma_v}\le\sqrt2$. The two-row H\"older inequality \eqref{eq:holder} gives
\[
\Sc_\tau\le\prod_{u\in R}(a_u+b_u)^{1/h}\prod_{v\in S\setminus R}(\sqrt{\alpha_v}+\sqrt{\gamma_v})^{1/h}\le2^{(h-k)/(2h)} .
\]

For sharpness, take a star with $h$ two-qubit sources in the Bell state $\Phi$. Let the leaf algebras be $D_2(\C)\otimes I$ (diagonal, abelian) for $u\in R$ and $M_2(\C)\otimes I$ for $v\notin R$, and give the hub the full commutant. Choose $A_{u,0}=I$, $A_{u,1}=0$ for $u\in R$, rotated Pauli settings for $v\notin R$, and $B_0=\bigotimes_{v\notin R}\widehat Z_v$, $B_1=\bigotimes_{v\notin R}\widehat X_v$. Then $I=J=2^{-k}2^{-(h-k)/2}$, so $\Sc=2\cdot2^{-(h+k)/(2h)}=2^{(h-k)/(2h)}$ in a source-product, hence $S$-compatible, state. 
\end{proof}

\begin{theorem}\label{thm:constant}
Fix the party algebras of an IC-CAM. Let $\alpha\le\bar\beta$ be the endpoints of $\mathrm{ran}_{\mathcal{NS}}(\Sc^*)$, for the aggregate or for the local optimization.
\begin{enumerate}[label=(\alph*)]
\item Suppose there are admissible settings $a_k$ and real numbers $p,q$ with
\begin{equation}\label{eq:PQconv}
P_{a_k}\to pI,\qquad Q_{a_k}\to qI\qquad\text{in the weak operator topology}.
\end{equation}
Put $s=|p|^{1/h}+|q|^{1/h}$. Then $\Sc_\tau(a_k)\to s$ for every normal state $\tau$ on $\B(H)$. Hence $\Sc^*_\tau\ge s$ for all $\tau\in\mathcal{NS}$, that is, $\alpha\ge s$. If $s=\bar\beta$, then $\mathrm{ran}_{\mathcal{NS}}(\Sc^*)=\{\bar\beta\}$.
\item Let $h=1$. The following are equivalent:
\begin{enumerate}[label=(\arabic*)]
\item $\Sc^*_\tau=\bar\beta$ for every normal state $\tau$ on $\B(H)$;
\item there are admissible settings $a_k$ with $C_{a_k}\sconv\bar\beta I$.
\end{enumerate}
More generally, if some faithful normal state $\rho$ satisfies $\Sc^*_\rho=\bar\beta$, then (2) holds. Conversely, if $C_{a_k}\to\delta I$ in the weak operator topology, then $\Sc^*_\tau\ge\delta$ for every $\tau\in\mathcal{NS}$.
\item Let $h\ge2$. If some faithful normal state $\rho$ on $\B(H)$ satisfies $\Sc^*_\rho=2^{1-1/h}$, then there are admissible settings $a_k$ such that
\[
C_{a_k}\sconv I,\qquad \rho(P_{a_k})\to\tfrac12,\qquad \rho(Q_{a_k})\to\tfrac12 .
\]
Consequently $\tau(P_{a_k})+\tau(Q_{a_k})\to1$ for every normal state $\tau$. If, in addition, $P_{a_k}-Q_{a_k}\to0$ weakly, then $\Sc^*_\tau=2^{1-1/h}$ for every normal state $\tau$.
\end{enumerate}
\end{theorem}

\begin{proof}
(a) On bounded sets the weak operator topology coincides with the $\sigma$-weak topology, and normal states are $\sigma$-weakly continuous. Hence $\tau(P_{a_k})\to p$ and $\tau(Q_{a_k})\to q$, so $\Sc_\tau(a_k)\to s$ and $\Sc^*_\tau\ge s$. If $s=\bar\beta$, then $\bar\beta\le\alpha\le\bar\beta$.

(b) For $h=1$ and $S=\{v\}$, sign normalization gives $\Sc^*_\tau=\sup_a\tau(C_a)$. This is the CHSH quantity $\beta_\tau(\M_{A_v},\N_{\Sbar})$ (aggregate) or its local restriction. In particular $\tau\mapsto\Sc^*_\tau$ is a supremum of linear functionals. For every unit vector $e$ and every admissible $a$, $\langle e,C_ae\rangle\le\Sc^*_{\omega_e}\le\bar\beta$. Replacing $(A_{v,0},A_{v,1})$ by $(-A_{v,0},-A_{v,1})$ turns $C_a$ into $-C_a$, so also $-\langle e,C_ae\rangle\le\bar\beta$. Thus $\|C_a\|\le\bar\beta$.

(2)$\Rightarrow$(1): for normal $\tau$, $\Sc^*_\tau\ge\tau(C_{a_k})\to\bar\beta$, and $\Sc^*_\tau\le\bar\beta$ by definition. The last assertion of (b) is (a) applied to $C_{a_k}$.

(1)$\Rightarrow$(2): since $H$ is separable, there is a faithful normal state $\rho=\sum_jp_j|e_j\rangle\langle e_j|$, with $p_j>0$, $\sum_jp_j=1$ and $\{e_j\}$ an orthonormal basis. So it suffices to prove the ``more generally'' statement. Choose $a_k$ with $\rho(C_{a_k})\to\bar\beta$ and put $E_k=\bar\beta I-C_{a_k}$. Then $0\le E_k\le2\bar\beta I$, so $E_k^2\le2\bar\beta E_k$. Since $\rho(E_k)=\sum_jp_j\langle e_j,E_ke_j\rangle\to0$ with nonnegative terms, $\langle e_j,E_ke_j\rangle\to0$ for every $j$. Hence
\[
\|E_ke_j\|^2=\langle e_j,E_k^2e_j\rangle\le2\bar\beta\langle e_j,E_ke_j\rangle\longrightarrow0 .
\]
The sequence $(E_k)$ is bounded and $\{e_j\}$ has dense span, so $E_k\sconv0$, i.e. $C_{a_k}\sconv\bar\beta I$.

(c) By the proof of Theorem~\ref{thm:general}(i), $|\sigma(P_a)|+|\sigma(Q_a)|\le1$ for every state $\sigma$ and every $a$ when $h\ge2$. Applied to vector states, this gives $\|C_a\|\le1$. Choose $a_k$ with $\Sc_\rho(a_k)\to2^{1-1/h}$, sign-normalized so that $x_k=\rho(P_{a_k})\ge0$ and $y_k=\rho(Q_{a_k})\ge0$. By \eqref{eq:concavity},
\[
x_k^{1/h}+y_k^{1/h}\le2\Big(\frac{x_k+y_k}{2}\Big)^{1/h}\le2^{1-1/h}.
\]
The first inequality is an equality only for $x_k=y_k$. Every limit point $(x,y)$ of $(x_k,y_k)$ therefore satisfies $x+y=1$ and $x=y$. Hence $x_k,y_k\to\frac12$ and $\rho(C_{a_k})\to1$. The argument of (b), with $\bar\beta$ replaced by $1$, gives $C_{a_k}\sconv I$. Normality yields $\tau(C_{a_k})\to1$ for every normal $\tau$. If moreover $P_{a_k}-Q_{a_k}\to0$ weakly, then $P_{a_k},Q_{a_k}\to\frac12I$ weakly, and (a) gives $\Sc^*_\tau\ge2\cdot2^{-1/h}=2^{1-1/h}$. The reverse inequality is Theorem~\ref{thm:general}(i).
\end{proof}

\begin{theorem}\label{thm:structure}
Fix a finite SS-CAM configuration, a nonempty independent set $S$ with $h=|S|$, and the support-block notation of Theorem~\ref{thm:ssbound}. Suppose there are admissible (aggregate or local) settings $a_k$ with $P_{a_k}\to pI$ and $Q_{a_k}\to qI$ in the weak operator topology. Put $s=|p|^{1/h}+|q|^{1/h}$. Then:
\begin{enumerate}[label=(\roman*)]
\item $\Sc^*_\tau\ge s$ for every normal state $\tau$ on $\B(H)$, and $s\le\sqrt2$.
\item For every $v\in S$ and every normal state $\varphi_v$ on $\B(H_v)$,
\begin{equation}\label{eq:betalower}
\beta_{\varphi_v}(\N_v,\N_v^c)\ge2^{-(h-1)/2}s^h .
\end{equation}
\item If $s>2^{(h-1)/(2h)}$, then no $\N_v$, $v\in S$, is abelian, and no $\N_v$ is a type~I factor. More generally, no $\N_v$ admits a normal state $\varphi_v$ on $\B(H_v)$ that is a product state on $\N_v\vee\N_v^c$.
\item If $s=\sqrt2$ and each $\N_v$ is a factor with a cyclic and separating vector on $H_v$, then every $\N_v$ is strongly stable. In a standard FCP-CAM, the converse holds by Theorem~\ref{thm:fcp}: strong stability of all $\N_v$ produces such a sequence with $p=q=2^{-h/2}$.
\item The threshold in (iii) is sharp. In the star of Theorem~\ref{thm:restricted} with $r=h-1$ and abelian $\M_i=\C I_{H_i}$ for the single index $i\notin T$, the sequence constructed there satisfies $P_{a_k},Q_{a_k}\sconv2^{-h+(h-1)/2}I$. Thus $s=2^{(h-1)/(2h)}$, although the corresponding selected algebra is abelian.
\end{enumerate}
\end{theorem}

\begin{proof}
(i) The lower bound is Theorem~\ref{thm:constant}(a). Normal support-block-product states are $S$-compatible by \eqref{eq:implications}, so Theorem~\ref{thm:general}(ii) gives $s\le\Sc^*_\tau\le\sqrt2$ for them.

(ii) Fix $v$ and $\varphi_v$, and complete it to a normal support-block-product state $\tau$. By (i) and Theorem~\ref{thm:ssbound},
\[
s\le\Sc^*_\tau\le2^{(h-1)/(2h)}\beta_{\varphi_v}(\N_v,\N_v^c)^{1/h}.
\]
Raising this to the $h$-th power gives \eqref{eq:betalower}.

(iii) If $s>2^{(h-1)/(2h)}$, then \eqref{eq:betalower} gives $\beta_{\varphi_v}(\N_v,\N_v^c)>1$ for every normal $\varphi_v$. If $\N_v$ is abelian, then $[A_0,A_1]=0$ for all settings in $\N_v$, so $|F|+|G|\le I$. Since $D_y\in\N_v^c$ commute with $F,G$, we get $|\varphi(FD_0+GD_1)|\le\varphi(|F|)+\varphi(|G|)\le1$ for every state. Hence $\beta\equiv1$, a contradiction. If $\varphi_v$ is a product state on $\N_v\vee\N_v^c$, then
\[
|\varphi_v(FD_0+GD_1)|\le|\varphi_v(F)|+|\varphi_v(G)|=\max_x|\varphi_v(A_x)|\le1,
\]
so $\beta_{\varphi_v}=1$, again a contradiction. Finally, if $\N_v$ is a type~I factor, then $H_v\cong K_1\otimes K_2$ with $\N_v=\B(K_1)\otimes I$ and $\N_v^c=I\otimes\B(K_2)$. Any product unit vector $\xi\otimes\eta$ defines such a product state.

(iv) For $s=\sqrt2$, \eqref{eq:betalower} gives $\beta_{\varphi_v}(\N_v,\N_v^c)\ge\sqrt2$, hence $=\sqrt2$, for every normal $\varphi_v$. Theorem~\ref{thm:SWnormal} yields strong stability. The converse statement is the proof of Theorem~\ref{thm:fcp}, (i)$\Rightarrow$(ii).

(v) In the proof of Theorem~\ref{thm:restricted}, accessible leaves have $F_i=Z_{i,k}/\sqrt2$, $G_i=X_{i,k}/\sqrt2$ and inaccessible leaves have $F_i=G_i=I/2$. Hence $P_{a_k}=2^{-(h-r)}2^{-r/2}\prod_{i\in T}Z_{i,k}\widehat Z_{i,k}\sconv2^{-h+r/2}I$, and similarly for $Q_{a_k}$. With $r=h-1$ this gives $s=2(2^{-h+(h-1)/2})^{1/h}=2^{(h-1)/(2h)}$.
\end{proof}

\section{Quantum field theory: geometry of the ports}\label{sec:qft}
In this section the sources are mutually uncoupled massive real Klein--Gordon fields in four-dimensional Minkowski spacetime, and the ports of a source are algebras of spacetime regions. The model is then decided by geometry. If the two endpoints of every source use complementary wedges, wedge duality gives a standard FCP-CAM. If they use regions separated by a positive distance, the configuration is an SS-CAM that is not an FCP-CAM. If a single field serves all parties, only the commutation relations of an IC-CAM remain. Subsections~\ref{sec:qftfcp}--\ref{sec:qftic} treat these three cases in turn, and Table~\ref{tab:qft} collects the results.

\subsection{Free fields and regions}
Use units $c=\hbar=1$ and the Minkowski metric of signature $(+---)$. For $m>0$ set
\[
E_m(\mathbf p)=\sqrt{|\mathbf p|^2+m^2},\qquad \mathfrak h_m=L^2\Big(\mathbb R^3,\frac{d^3p}{2E_m(\mathbf p)}\Big),\qquad \mathcal H_m=\Gamma_s(\mathfrak h_m)=\bigoplus_{j=0}^\infty\mathfrak h_m^{\otimes_sj}.
\]
Here $\Gamma_s$ denotes bosonic Fock space, with vacuum $\Omega_m=(1,0,0,\dots)$. If $f$ is a real smooth compactly supported spacetime test function, let $k_mf$ be its Fourier transform restricted to the positive mass shell, with a fixed Fourier normalization. The smeared real field $\phi_m(f)=a^*(k_mf)+a(k_mf)$ obeys $(\Box+m^2)\phi_m=0$ in the distributional sense. The bounded Weyl operators $W_m(f)=\exp(i\phi_m(f))$ satisfy
\[
W_m(f)W_m(g)=e^{-i\sigma_m(f,g)/2}W_m(f+g),\qquad \sigma_m(f,g)=2\,\mathrm{Im}\langle k_mf,k_mg\rangle .
\]
For spacelike separated supports this symplectic form vanishes. The local observable net is
\begin{equation}\label{eq:net}
\A_m(\mathcal O)=\{W_m(f):f\in C_c^\infty(\mathcal O,\mathbb R)\}''\subseteq\B(\mathcal H_m).
\end{equation}
It is isotonic, and algebras of spacelike separated regions commute. Time translations are implemented by $e^{itH_m}$, where $H_m=d\Gamma(E_m)$ satisfies $H_m\Omega_m=0$ and
\begin{equation}\label{eq:gap}
H_m\ge m\quad\text{on }\Omega_m^\perp .
\end{equation}

The right and left wedges are
\[
W_R=\{(t,\mathbf x):x^1>|t|\},\qquad W_L=\{(t,\mathbf x):x^1<-|t|\}.
\]
Each is the causal complement of the other. We write $\mathbf e_0,\mathbf e_1$ for the unit vectors in the $t$ and $x^1$ directions. In what follows a \emph{region} is a double cone or a Poincar\'e transform of $W_R$. We use the following known facts for the massive free field.
\begin{enumerate}[label=(F\arabic*)]
\item For every region $\mathcal O$, $\A_m(\mathcal O)$ is a type III factor, and $\Omega_m$ is cyclic and separating for it \cite{Araki1,Araki2,BDF}.
\item Wedge duality holds: $\A_m(W_R)'=\A_m(W_L)$ \cite{BW1}.
\item If $\mathcal O,\widehat{\mathcal O}$ are double cones with $\overline{\mathcal O}\subset\widehat{\mathcal O}$, there is a type I factor $\mathcal F$ with $\A_m(\mathcal O)\subseteq\mathcal F\subseteq\A_m(\widehat{\mathcal O})$ (split property) \cite{Buchholz,DL}.
\end{enumerate}

\subsection{FCP-CAM: complementary wedges}\label{sec:qftfcp}
Throughout this subsection the model is the \emph{standard FCP-CAM}. We begin with two field species and an entanglement-swapping network.

\begin{figure}[ht]
\centering
\begin{tikzpicture}[scale=1.1]
\fill[blue!8] (0,0)--(-2.2,1.6)--(-2.2,-1.6)--cycle;
\fill[orange!12] (0,0)--(2.2,1.6)--(2.2,-1.6)--cycle;
\draw[dashed] (-2.2,-1.6)--(2.2,1.6);
\draw[dashed] (-2.2,1.6)--(2.2,-1.6);
\draw[->] (-2.6,0)--(2.8,0) node[right]{$x^1$};
\draw[->] (0,-1.8)--(0,2) node[above]{$t$};
\node at (-1.5,0.45) {$W_L$};
\node at (1.5,0.45) {$W_R$};
\node[font=\footnotesize,align=center] at (-1.65,-0.45) {$B$: fields\\ 1 and 2};
\node[font=\footnotesize,align=center] at (1.55,-0.45) {$A$: field 1\\ $C$: field 2};
\end{tikzpicture}
\hfill
\begin{tikzpicture}[scale=1.1]
\fill[blue!8] (-0.45,0)--(-2.2,1.35)--(-2.2,-1.35)--cycle;
\fill[orange!12] (0.45,0)--(2.2,1.35)--(2.2,-1.35)--cycle;
\draw[dashed] (-0.45,0)--(-2.2,1.35) (-0.45,0)--(-2.2,-1.35);
\draw[dashed] (0.45,0)--(2.2,1.35) (0.45,0)--(2.2,-1.35);
\draw[->] (-2.6,0)--(2.8,0) node[right]{$x^1$};
\draw[->] (0,-1.8)--(0,2) node[above]{$t$};
\draw[<->] (-0.45,-0.3)--(0.45,-0.3);
\node[font=\footnotesize,fill=white,inner sep=1.5pt] at (0,-0.62) {$a_i$};
\node at (-1.65,0.4) {$Q_i$};
\node at (1.65,0.4) {$\mathcal O_i$};
\end{tikzpicture}
\caption{Left: complementary wedges, the standard FCP-CAM of \eqref{eq:qftparties}. Right: separated wedges, an SS-CAM that is not an FCP-CAM (Subsection~\ref{sec:qftvac}). Transverse coordinates are suppressed.}\label{fig:wedges}
\end{figure}
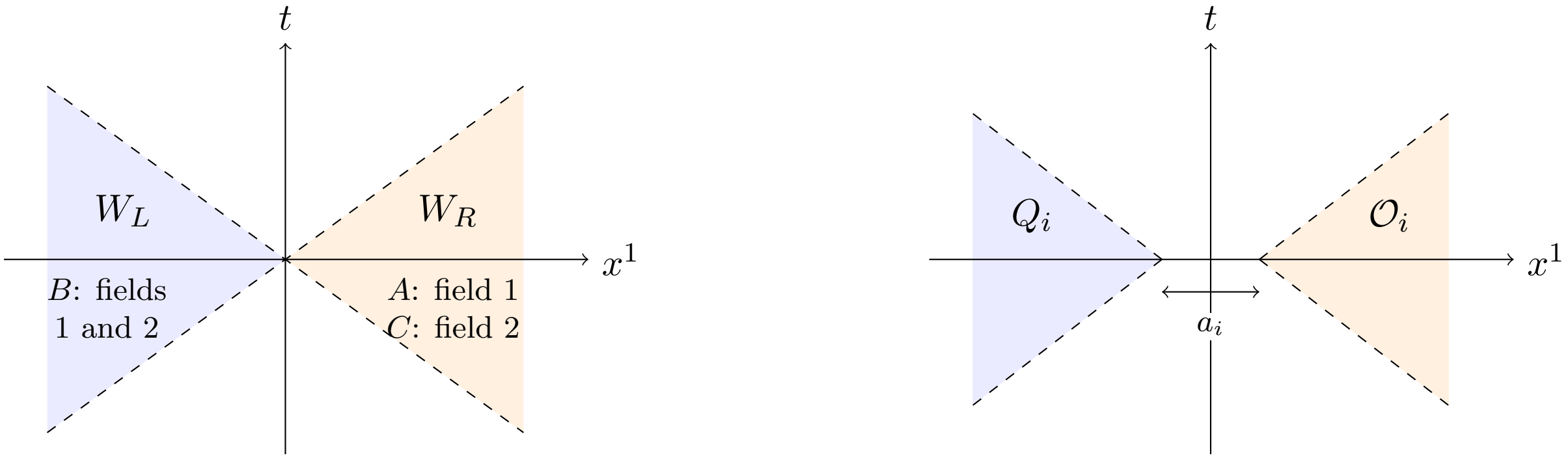

Take two species with arbitrary masses $m_1,m_2>0$ and set
\begin{equation}\label{eq:qftparties}
\begin{aligned}
\M_A&=\A_{m_1}(W_R)\otimes I,\\
\M_B&=\A_{m_1}(W_L)\vt\A_{m_2}(W_L),\\
\M_C&=I\otimes\A_{m_2}(W_R).
\end{aligned}
\end{equation}
These algebras commute and jointly generate $\B(\mathcal H_{m_1}\otimes\mathcal H_{m_2})$. The two endpoint parties use different field species in the same right wedge, so their commutativity comes from species independence.

\begin{theorem}\label{thm:qft}
Let $m_1,m_2>0$, and let $\Sc^*_\tau$ be the two-source functional \eqref{eq:bilocal} for the algebras \eqref{eq:qftparties} on $H=\mathcal H_{m_1}\otimes\mathcal H_{m_2}$. For every normal state $\tau$ on $\B(H)$,
\begin{equation}\label{eq:qftvalue}
\Sc^*_\tau=\sqrt2 .
\end{equation}
One common sequence of endpoint settings and four-outcome middle projective measurements $\{q_{r,s,k}:r,s\in\{+1,-1\}\}$ approaches this value for every such $\tau$, with middle observables
\[
B_0^{(k)}=\sum_{r,s}r\,q_{r,s,k},\qquad B_1^{(k)}=\sum_{r,s}s\,q_{r,s,k}.
\]
In particular, requiring the two middle settings to be commuting self-adjoint unitaries does not change the supremum. Convergence is pointwise in the normal state.
\end{theorem}

\begin{proof}
Put $\M_i=\A_{m_i}(W_R)$. By (F1) and (F2), each $\M_i$ is a factor with cyclic and separating vector $\Omega_{m_i}$, and $\M_i'=\A_{m_i}(W_L)$. Theorem~3.3(i) of Summers--Werner \cite{SW3} states in this free-field setting that
\[
\beta_\varphi\big(\A_{m_i}(W_R),\A_{m_i}(W_L)\big)=\sqrt2
\]
for every normal state $\varphi$ on $\B(\mathcal H_{m_i})$. Therefore Theorem~\ref{thm:SWnormal} implies $\M_i\cong\M_i\vt R$. This verifies strong stability of the actual represented source factors.

By wedge duality, \eqref{eq:qftparties} has precisely the full-port form \eqref{eq:chainfcp}. Theorem~\ref{thm:chain}(iv) proves \eqref{eq:qftvalue} and provides a common sequence. In that construction the middle settings are
\[
B_0^{(k)}=\widehat Z_{1,k}\otimes\widehat Z_{2,k},\qquad B_1^{(k)}=\widehat X_{1,k}\otimes\widehat X_{2,k}.
\]
They are self-adjoint unitaries and commute, because the two sourcewise anticommutation signs cancel. Consequently
\[
q_{r,s,k}=\frac14(I+rB_0^{(k)})(I+sB_1^{(k)}),\qquad r,s\in\{+1,-1\},
\]
are mutually orthogonal projections summing to $I$ and have $B_0^{(k)},B_1^{(k)}$ as their output parities. Together with the upper bound of Theorem~\ref{thm:chain}(i), this also shows that commuting middle settings give the same supremum.
\end{proof}

In the language of Subsection~\ref{sec:range}, $\mathrm{ran}_{\mathcal{NS}}(\Sc^*)=\{\sqrt2\}$, with $P_{a_k},Q_{a_k}\sconv\frac12I$ and $C_{a_k}\sconv I$. The next theorem treats an arbitrary graph, and determines the range exactly also when $h\ge3$.

\begin{theorem}\label{thm:qftgraph}
Consider a finite network with bipartite sources. To each source $e=\{u,w\}$ assign a mass $m_e>0$ and an orientation, and put $H_e=\mathcal H_{m_e}$, $\mathcal P_{e,u}=\A_{m_e}(W_R)$, $\mathcal P_{e,w}=\A_{m_e}(W_L)$. Let $S$ be a nonempty independent set with $h=|S|$ and $E(v)\ne\varnothing$ for all $v\in S$. Then the following hold.
\begin{enumerate}[label=(\roman*)]
\item The configuration is a standard FCP-CAM in which every port is strongly stable. For every normal $S$-compatible state $\tau$, in particular for the product vacuum, $\Sc^*_{\tau,\mathrm{loc}}=\Sc^*_\tau=\sqrt2$.
\item If $h\le2$, both optimized values equal $\sqrt2$ for every normal state on $\B(H)$.
\item If $h\ge3$, then for both the aggregate and the local optimization
\[
\mathrm{ran}_{\mathcal{NS}}(\Sc^*)=[\sqrt2,\,2^{1-1/h}].
\]
Both endpoints are attained, the lower one by the product vacuum.
\end{enumerate}
\end{theorem}

\begin{proof}
By (F1) and (F2) the configuration is a standard FCP-CAM, and strong stability of $\A_{m_e}(W_R)$ was shown in the proof of Theorem~\ref{thm:qft}. It passes to $\A_{m_e}(W_L)$, which is unitarily equivalent to it by a rotation. For $v\in S$ choose $e(v)=\{v,w(v)\}\in E(v)$. Independence of $S$ gives $w(v)\notin S$, and \eqref{eq:placement} holds because each party has its full port. Theorem~\ref{thm:placement} proves (i), (ii) and the bound $\Sc^*_{\tau,\mathrm{loc}}\ge\sqrt2$ for all normal $\tau$. Theorem~\ref{thm:general}(i) gives the upper bound $2^{1-1/h}$.

It remains to attain $2^{1-1/h}$ for $h\ge3$. For $v\in S$ choose a projection $p_v\in\M_{A_v}$ with $0\ne p_v\ne I$. The algebras $\M_{A_v}$, $v\in S$, act on disjoint tensor factors, so there are unit vectors $\xi$ and $\eta$ with $p_v\xi=\xi$ and $p_v\eta=0$ for all $v\in S$. Take $\rho=\frac12(\omega_\xi+\omega_\eta)$, $A_{v,0}=I$, $A_{v,1}=2p_v-I$ and $B_0=B_1=I$. Then $F_v=p_v$, $G_v=I-p_v$, hence $I_\rho=J_\rho=\frac12$ and $\Sc_\rho=2^{1-1/h}$. Finally, the range is an interval by Theorem~\ref{prop:range}(iii), whose proof applies to either optimization.
\end{proof}

\subsection{From the IC-CAM to separated regions: a correlation bound}\label{sec:qftcorr}
The full-port hypothesis fails as soon as the two regions of a source are pulled apart. To treat this case we first prove a bound at the \emph{IC-CAM} level, which uses neither source spaces nor ports. For commuting von Neumann algebras $\mathcal X,\mathcal Y$ and a state $\tau$ on $\mathcal X\vee\mathcal Y$, let $\mathrm{var}_\tau(X)=\tau(X^2)-\tau(X)^2$ and define the self-adjoint maximal correlation
\begin{equation}\label{eq:maxcorr}
\rho_\tau(\mathcal X:\mathcal Y)=\sup\big\{|\tau(XY)-\tau(X)\tau(Y)|:X=X^*\in\mathcal X,\ Y=Y^*\in\mathcal Y,\ \mathrm{var}_\tau(X),\mathrm{var}_\tau(Y)\le1\big\}.
\end{equation}
By the Cauchy--Schwarz inequality $0\le\rho_\tau\le1$. The restriction to self-adjoint elements is essential. In quantum field theory the unrestricted supremum in the vacuum equals one at every distance, by the Reeh--Schlieder property.

\begin{lemma}\label{lem:ellipse}
Let $\M$ be a von Neumann algebra, $\tau$ a state on $\M$, $0\le\mu\le1$, and let $A_0,A_1\in\M$ be self-adjoint contractions with $F=\frac12(A_0+A_1)$, $G=\frac12(A_0-A_1)$. Put $\|X\|_\mu=\big((1-\mu^2)\tau(X)^2+\mu^2\tau(X^2)\big)^{1/2}$ for $X=X^*$. Then
\[
\|F\|_\mu+\|G\|_\mu\le\sqrt{1+\mu^2}.
\]
\end{lemma}

\begin{proof}
Let $\Omega$ be the GNS vector of $\tau$, and let $\mathcal K$ be the real Hilbert space $\mathbb R\oplus\mathcal H_\tau$ with inner product $\mathrm{Re}\langle\cdot,\cdot\rangle$ on the second summand. For $X=X^*$ put $\widehat X=(\tau(X),(X-\tau(X))\Omega)$. Then $\|\widehat X\|^2=\tau(X^2)$, and $\|X\|_\mu=\|\Lambda\widehat X\|$ with $\Lambda=1\oplus\mu$. Choose unit vectors $e_0,e_1\in\mathcal K$ with $\|\Lambda\widehat F\|=\langle e_0,\Lambda\widehat F\rangle$ and $\|\Lambda\widehat G\|=\langle e_1,\Lambda\widehat G\rangle$. Since $\|\widehat A_x\|\le1$,
\[
\|F\|_\mu+\|G\|_\mu=\tfrac12\langle\Lambda(e_0+e_1),\widehat A_0\rangle+\tfrac12\langle\Lambda(e_0-e_1),\widehat A_1\rangle\le\tfrac12\|\Lambda(e_0+e_1)\|+\tfrac12\|\Lambda(e_0-e_1)\|.
\]
The vectors $e_0\pm e_1$ are orthogonal, so $e_0+e_1=2\cos\theta\,c$ and $e_0-e_1=2\sin\theta\,c'$ with orthonormal $c,c'$ and $\theta\in[0,\pi/2]$. The right-hand side is at most $(\|\Lambda c\|^2+\|\Lambda c'\|^2)^{1/2}$. If $c_0,c_0'$ are the first coordinates of $c,c'$, Bessel's inequality gives $c_0^2+c_0'^2\le1$, hence $\|\Lambda c\|^2+\|\Lambda c'\|^2=2\mu^2+(1-\mu^2)(c_0^2+c_0'^2)\le1+\mu^2$.
\end{proof}

\begin{theorem}\label{thm:corr}
Fix an IC-CAM configuration and a nonempty independent set $S$ with $h=|S|$. Let $\tau$ be an $S$-compatible state on $\N$, and put $\rho=\rho_\tau\big(\bigvee_{v\in S}\M_{A_v}:\N_{\Sbar}\big)$. Then
\begin{equation}\label{eq:corrbound}
1\le\Sc^*_{\tau,\mathrm{loc}}\le\Sc^*_\tau\le\sqrt{1+\rho^{2/h}}.
\end{equation}
\end{theorem}

\begin{proof}
Put $X=\prod_{v\in S}F_v$, $f_v=\tau(F_v)$ and $\alpha_v=\tau(F_v^2)$. Compatibility gives $\tau(X)=\prod_vf_v$ and $\tau(X^2)=\prod_v\alpha_v$. By \eqref{eq:maxcorr} and the Cauchy--Schwarz inequality in $\mathbb R^2$,
\[
|I_\tau|\le|\tau(B_0)|\,|\tau(X)|+\rho\,\mathrm{var}_\tau(B_0)^{1/2}\mathrm{var}_\tau(X)^{1/2}\le\big(\tau(X)^2+\rho^2\,\mathrm{var}_\tau(X)\big)^{1/2},
\]
because $\tau(B_0)^2+\mathrm{var}_\tau(B_0)=\tau(B_0^2)\le1$. With $\mu=\rho^{1/h}$ this reads
\[
|I_\tau|^2\le(1-\mu^{2h})\prod_vf_v^2+\mu^{2h}\prod_v\alpha_v .
\]
We claim that the right-hand side is at most $\prod_v\big((1-\mu^2)f_v^2+\mu^2\alpha_v\big)$. If some $\alpha_v=0$, both sides vanish. Otherwise divide by $\prod_v\alpha_v$ and put $r_v=f_v^2/\alpha_v\in[0,1]$. Both sides are then affine in each $r_v$ separately, so it suffices to compare them for $r\in\{0,1\}^S$. If all $r_v=1$, both sides are $1$. If exactly $j\ge1$ of the $r_v$ vanish, the inequality reads $\mu^{2h}\le\mu^{2j}$, which holds since $j\le h$.

Thus $|I_\tau|\le\prod_v\|F_v\|_\mu$, and likewise $|J_\tau|\le\prod_v\|G_v\|_\mu$. The two-row H\"older inequality \eqref{eq:holder} and Lemma~\ref{lem:ellipse} give
\[
\Sc_\tau\le\prod_{v\in S}\big(\|F_v\|_\mu+\|G_v\|_\mu\big)^{1/h}\le\sqrt{1+\mu^2}.\qedhere
\]
\end{proof}

For $\rho=1$ the bound is the compatible bound $\sqrt2$, and for $\rho=0$ it is $1$. Theorem~\ref{thm:corr} therefore interpolates between maximal violation and no violation. For $h=1$ it bounds the CHSH quantity by $\sqrt{1+\rho^2}$.

In a massive theory the correlation $\rho$ is controlled by the distance. The estimate is of the type proved by Fredenhagen \cite{Fredenhagen}. We give the short argument, because we need it for several fields with different masses and distances at once.

\begin{lemma}\label{lem:cluster}
Let $K\ge0$ be a self-adjoint operator on a Hilbert space $\mathcal K$ with a unit vector $\Omega$, $K\Omega=0$, and $K\ge\kappa>0$ on $\Omega^\perp$. Let $X,Y$ be bounded self-adjoint operators such that $X$ commutes with $Y(t)=e^{itK}Ye^{-itK}$ for $|t|<1$. Then
\[
|\omega_\Omega(XY)-\omega_\Omega(X)\omega_\Omega(Y)|\le e^{-\kappa}\,\mathrm{var}_{\omega_\Omega}(X)^{1/2}\,\mathrm{var}_{\omega_\Omega}(Y)^{1/2}.
\]
\end{lemma}

\begin{proof}
Subtracting multiples of $I$, assume $\omega_\Omega(X)=\omega_\Omega(Y)=0$, and put $M=\|X\Omega\|\,\|Y\Omega\|$. We may assume $M>0$. Define
\[
g(z)=\langle X\Omega,e^{izK}Y\Omega\rangle\ (\mathrm{Im}\,z\ge0),\qquad g(z)=\langle Y\Omega,e^{-izK}X\Omega\rangle\ (\mathrm{Im}\,z\le0).
\]
For real $t$ the two expressions are $\omega_\Omega(XY(t))$ and $\omega_\Omega(Y(t)X)$, which agree for $|t|<1$. Each expression is analytic in the open half plane and continuous up to the real line. Hence $g$ is analytic on $D=\mathbb C\setminus\{t\in\mathbb R:|t|\ge1\}$. Since $X\Omega,Y\Omega\in\Omega^\perp$, we have $|g(z)|\le Me^{-\kappa|\mathrm{Im}\,z|}$.

Let $u(z)=\mathrm{Re}\sqrt{1-z^2}$ with the branch that is positive at $z=0$. This function is harmonic on $D$ and tends to $0$ on the cuts, and $u(z)-|\mathrm{Im}\,z|\to0$ as $|z|\to\infty$. Therefore $\log|g|+\kappa u$ is subharmonic on $D$ and bounded above, and its upper limits on the cuts and at infinity are at most $\log M$. The maximum principle gives $\log|g(0)|+\kappa\le\log M$, which is the claim.
\end{proof}

\subsection{SS-CAM: vacuum correlations at a distance}\label{sec:qftvac}
Consider a star with hub $0$, leaves $1,\dots,h$ and masses $m_1,\dots,m_h>0$. For each $i$ fix spacelike separated regions $\mathcal O_i$ (leaf) and $Q_i$ (hub). On $H=\bigotimes_i\mathcal H_{m_i}$ put
\begin{equation}\label{eq:qftstar}
\M_{A_i}=\A_{m_i}(\mathcal O_i)\otimes I_{\ne i},\qquad \M_{A_0}=\D=\bigotimes_{i=1}^h\A_{m_i}(Q_i).
\end{equation}
Locality gives $\D\subseteq\bigotimes_i\A_{m_i}(\mathcal O_i)'$, so \eqref{eq:qftstar} is an \emph{SS-CAM}. It is an FCP-CAM exactly when $\A_{m_i}(Q_i)=\A_{m_i}(\mathcal O_i)'$ for all $i$. For $h=2$ it is an entanglement-swapping network. Let $\delta_i\ge0$ be the supremum of all $\delta\ge0$ such that $\mathcal O_i+t\mathbf e_0$ is spacelike separated from $Q_i$ for $|t|<\delta$. For $\mathcal O_i=W_R+a_i\mathbf e_1$ and $Q_i=W_L$ one has $\delta_i=a_i$.

\begin{example}\label{ex:labs}
Let $\mathcal O_A,\mathcal O_B,\mathcal O_C$ be mutually spacelike separated double cones. The choice $\mathcal O_1=\mathcal O_A$, $\mathcal O_2=\mathcal O_C$, $Q_1=Q_2=\mathcal O_B$ in \eqref{eq:qftstar} describes an entanglement-swapping network with three bounded laboratories, in which $A$ and $B$ share the first field and $B$ and $C$ share the second. This is not possible in \eqref{eq:qftparties}, where both endpoints occupy the same wedge. All results of this subsection and the next one apply to this network.
\end{example}

\begin{theorem}\label{thm:vacuum}
In the SS-CAM \eqref{eq:qftstar}, let $\tau_\Omega=\bigotimes_i\omega_{\Omega_{m_i}}$ be the product vacuum and put $\kappa=\min_im_i\delta_i$. Then
\begin{equation}\label{eq:vacbound}
1\le\Sc^*_{\tau_\Omega}\le\sqrt{1+e^{-2\kappa/h}}.
\end{equation}
If the hub is restricted to sourcewise product settings $B_y=\bigotimes_iB_{i,y}$ with self-adjoint contractions $B_{i,y}\in\A_{m_i}(Q_i)$, the corresponding supremum is at most $\prod_i(1+e^{-2m_i\delta_i})^{1/(2h)}$.
\end{theorem}

\begin{proof}
If $\kappa=0$, \eqref{eq:vacbound} is the compatible bound. Let $\kappa>0$ and choose $0<\delta_i'<\delta_i$. Put $K=\sum_i\delta_i'H_{m_i}$, where $H_{m_i}$ acts on the $i$-th tensor factor, and $\Omega=\bigotimes_i\Omega_{m_i}$. Then $K\Omega=0$, and by \eqref{eq:gap} $K\ge\kappa':=\min_im_i\delta_i'$ on $\Omega^\perp$, since a vector orthogonal to $\Omega$ is excited in at least one factor. The group $e^{itK}$ translates the $i$-th field in time by $\delta_i't$. Hence for $|t|<1$ the translates of $\D$ commute with $\bigvee_i\M_{A_i}$. Lemma~\ref{lem:cluster} gives $\rho_{\tau_\Omega}(\bigvee_i\M_{A_i}:\D)\le e^{-\kappa'}$. The product vacuum is leaf-compatible, so Theorem~\ref{thm:corr} applies, and $\delta_i'\uparrow\delta_i$ gives \eqref{eq:vacbound}.

For sourcewise product settings, $|I_{\tau_\Omega}|=\prod_i|\omega_{\Omega_{m_i}}(B_{i,0}F_i)|$. With $\mu_i=e^{-m_i\delta_i}$, the first estimate in the proof of Theorem~\ref{thm:corr}, applied to one source, gives $|\omega_{\Omega_{m_i}}(B_{i,0}F_i)|\le\|F_i\|_{\mu_i}$, and similarly for $J_{\tau_\Omega}$. Apply \eqref{eq:holder} and Lemma~\ref{lem:ellipse} with the parameter $\mu_i$ for leaf $i$.
\end{proof}

\begin{corollary}\label{cor:distance}
If $\Sc^*_{\tau_\Omega}\ge s$ for some $s\in(1,\sqrt2]$ in the SS-CAM \eqref{eq:qftstar}, then at least one source satisfies
\[
m_i\delta_i\le\frac h2\log\frac1{s^2-1}.
\]
\end{corollary}

\begin{proof}
Solve $s\le\sqrt{1+e^{-2\kappa/h}}$ for $\kappa$.
\end{proof}

\begin{theorem}\label{thm:transition}
Let $\mathcal O_i=W_R+a_i\mathbf e_1$ with $a_i\ge0$ and $Q_i=W_L$, and let $\Sigma(a_1,\dots,a_h)$ be the value $\Sc^*_{\tau_\Omega}$ of the product vacuum.
\begin{enumerate}[label=(\roman*)]
\item $\Sigma$ is nonincreasing in each $a_i$. Moreover, $\Sigma\to\sqrt2=\Sigma(0,\dots,0)$ as $\max_ia_i\to0$, and $\Sigma\to1$ as $\min_ia_i\to\infty$.
\item If all $a_i>0$, then $\Sigma(a_1,\dots,a_h)\le\sqrt{1+e^{-2\min_im_ia_i/h}}<\sqrt2$, although every leaf algebra is a strongly stable factor with a cyclic and separating vector. In particular, the configuration is not an FCP-CAM.
\end{enumerate}
\end{theorem}

\begin{proof}
(i) Monotonicity follows from isotony of the net. At $a=0$ the configuration is the standard FCP-CAM of Theorem~\ref{thm:qftgraph}, so the value is $\sqrt2$. The limit at infinity is \eqref{eq:vacbound}. For the limit at zero, fix $\varepsilon>0$ and settings at $a=0$ whose value in $\tau_\Omega$ exceeds $\sqrt2-\varepsilon$. A test function with compact support in $W_R$ is supported in $W_R+a\mathbf e_1$ for small $a>0$. Hence the increasing union of the algebras $\A_{m_i}(W_R+a\mathbf e_1)$, $a>0$, is a strongly dense $*$-subalgebra of $\A_{m_i}(W_R)$. By Kaplansky's density theorem and separability, each leaf setting is the strong limit of a sequence of self-adjoint contractions in this union. With $B_0,B_1$ fixed, the functional is continuous under such limits. So there is $a_*>0$ with $\Sigma(a_*,\dots,a_*)>\sqrt2-2\varepsilon$, and monotonicity gives the same bound whenever $\max_ia_i\le a_*$.

(ii) The bound is \eqref{eq:vacbound} with $\delta_i=a_i$. Translation by $a_i\mathbf e_1$ is unitarily implemented and leaves the vacuum invariant, so $\A_{m_i}(W_R+a_i\mathbf e_1)$ inherits standardness and strong stability from $\A_{m_i}(W_R)$. If the configuration were an FCP-CAM, Theorem~\ref{thm:star} would give the value $\sqrt2$.
\end{proof}

Part (ii) shows that the full-port hypothesis in Theorems~\ref{thm:chain}(iv), \ref{thm:star} and \ref{thm:fcp} cannot be weakened to the SS-CAM. Strong stability is a property of the leaf algebras alone and is not affected by a translation. What is lost under translation is the access of the hub to the companion operators in the full commutant.

\subsection{SS-CAM: split sources, quantized ranges and generic violation}\label{sec:qftsplit}
We now let the state vary. Call $\mathcal O$ and $Q$ \emph{strictly separated} if $\mathcal O+x$ is spacelike separated from $Q$ for all $x$ in a neighborhood of $0$.

\begin{theorem}\label{thm:geometry}
In the SS-CAM \eqref{eq:qftstar} with $h\ge2$, let $T\subseteq\{1,\dots,h\}$ and $r=|T|$. Suppose that $(\mathcal O_i,Q_i)=(W_R,W_L)$ for $i\in T$, and that $\mathcal O_i,Q_i$ are strictly separated double cones for $i\notin T$. Then
\begin{equation}\label{eq:geomrange}
\mathrm{ran}_{\mathcal{SP}}(\Sc^*)=\big[2^{r/(2h)},\sqrt2\big],
\end{equation}
and both endpoints are attained.
\end{theorem}

\begin{proof}
\emph{Lower bound.} For $i\in T$ use Lemma~\ref{lem:bellpairs} with $\M_i=\A_{m_i}(W_R)$ and the rotated settings. For $i\notin T$ use $A_{i,0}=I$, $A_{i,1}=0$. The hub takes $B_0=\bigotimes_{i\in T}\widehat Z_{i,k}\otimes I$ and $B_1=\bigotimes_{i\in T}\widehat X_{i,k}\otimes I$, which lie in $\D$. As in Theorem~\ref{thm:mixedstar}(i), $P_{a_k},Q_{a_k}\sconv2^{-h+r/2}I$, so $\Sc^*_\tau\ge2^{r/(2h)}$ for every normal $\tau$.

\emph{The lower endpoint is attained.} Let $i\notin T$. By strict separation there is a double cone $\widehat{\mathcal O}_i\supset\overline{\mathcal O_i}$ that is spacelike separated from $Q_i$. By (F3) there is a type I factor $\mathcal F_i$ with $\A_{m_i}(\mathcal O_i)\subseteq\mathcal F_i\subseteq\A_{m_i}(\widehat{\mathcal O}_i)\subseteq\A_{m_i}(Q_i)'$. Write $\mathcal H_{m_i}=K_i\otimes K_i'$ with $\mathcal F_i=\B(K_i)\otimes I$. Then $\A_{m_i}(Q_i)\subseteq\mathcal F_i'=I\otimes\B(K_i')$. Let $\varphi_i$ be a product vector state on $K_i\otimes K_i'$ for $i\notin T$ and any normal state for $i\in T$. The state $\tau=\bigotimes_i\varphi_i$ factorizes between the leaves outside $T$ and the join of the hub with the leaves in $T$. Proposition~\ref{prop:starrange}(iii) with $R=T^c$ gives $\Sc^*_\tau\le2^{r/(2h)}$.

\emph{The upper endpoint is attained.} The bound $\sqrt2$ holds by compatibility. Let $i\notin T$. Both $\A_{m_i}(\mathcal O_i)$ and $\A_{m_i}(Q_i)$ are type III factors, so they contain anticommuting self-adjoint unitaries $Z_i,X_i$ and $\widehat Z_i,\widehat X_i$, respectively. The two copies of $M_2(\C)$ generated by them commute and generate a copy of $M_2(\C)\otimes M_2(\C)$. Hence $\frac14(I+Z_i\widehat Z_i)(I+X_i\widehat X_i)$ is a nonzero projection. Let $\varphi_i$ be the vector state of a unit vector in its range. Combining these settings with the sequences of Lemma~\ref{lem:bellpairs} for $i\in T$ gives $I,J\to2^{-h/2}$, hence the value $\sqrt2$.

Finally, $\mathrm{ran}_{\mathcal{SP}}(\Sc^*)$ is an interval by Proposition~\ref{prop:starrange}(i).
\end{proof}

The smallest value over normal source-product states thus takes one of the $h+1$ values $2^{r/(2h)}$, and it records how many sources have complementary wedges at their two ends. In contrast with Theorem~\ref{thm:mixedstar}, no type I leaf algebra occurs here, since all leaf algebras are of type III. For $r=0$ the range is all of $[1,\sqrt2]$. This covers the three laboratories of Example~\ref{ex:labs} when they are pairwise strictly separated. The endpoint $1$ is attained by special states only, as the next result shows. It is a network version of a theorem of Halvorson and Clifton \cite{HC}.

\begin{theorem}\label{thm:generic}
In the SS-CAM \eqref{eq:qftstar} with arbitrary spacelike separated regions $\mathcal O_i,Q_i$, the set
\[
\{\tau\in\mathcal{SP}:\Sc^*_\tau>1\}
\]
is norm open and norm dense in $\mathcal{SP}$.
\end{theorem}

\begin{proof}
Openness follows from the H\"older estimate in Proposition~\ref{prop:starrange}(i). For density let $\tau=\bigotimes_i\varphi_i\in\mathcal{SP}$. Fix $i$ and write $\M=\A_{m_i}(\mathcal O_i)$, $\mathcal Q=\A_{m_i}(Q_i)$. These are commuting type III factors on a separable space. Choose nonzero projections $\tilde p_n\in\M$ and $\tilde q_n\in\mathcal Q$ with $\tilde p_n\sconv0$ and $\tilde q_n\sconv0$, and put $p_n=I-\tilde p_n$, $q_n=I-\tilde q_n$. Then $p_nq_n\sconv I$, so the normalized states
\[
\varphi_i^{(n)}(X)=\varphi_i(p_nq_nXp_nq_n)/\varphi_i(p_nq_n)
\]
converge to $\varphi_i$ in norm.

The corners $\tilde p_n\M\tilde p_n$ and $\tilde q_n\mathcal Q\tilde q_n$ are type III factors, so they contain anticommuting self-adjoint unitaries $Z,X$ of the first corner and $\widehat Z,\widehat X$ of the second. Commuting factors satisfy $\tilde p_n\tilde q_n\ne0$. As in the previous proof there is a unit vector $\chi\in\tilde p_n\tilde q_n\mathcal H_{m_i}$ with $Z\widehat Z\chi=X\widehat X\chi=\chi$. For $0<\varepsilon<1$ put $\varphi_i^{n,\varepsilon}=(1-\varepsilon)\varphi_i^{(n)}+\varepsilon\,\omega_\chi$ and choose the self-adjoint contractions
\[
A_{i,0}=p_n+\tfrac{Z+X}{\sqrt2},\qquad A_{i,1}=p_n+\tfrac{Z-X}{\sqrt2},\qquad D_{i,0}=q_n+\widehat Z,\qquad D_{i,1}=\widehat X .
\]
Then $F_i=p_n+Z/\sqrt2$ and $G_i=X/\sqrt2$. On the support $p_nq_n$ of $\varphi_i^{(n)}$ the operator $F_iD_{i,0}$ acts as the identity and $G_iD_{i,1}$ as zero. On $\chi$ both act as multiplication by $1/\sqrt2$. Hence
\[
\varphi_i^{n,\varepsilon}(F_iD_{i,0})=1-\varepsilon+\varepsilon/\sqrt2,\qquad \varphi_i^{n,\varepsilon}(G_iD_{i,1})=\varepsilon/\sqrt2 .
\]
Use these settings on every source with the same $\varepsilon$, and $B_y=\bigotimes_iD_{i,y}\in\D$ at the hub. For $\tau'=\bigotimes_i\varphi_i^{n,\varepsilon}$ this gives $\Sc_{\tau'}=1+(\sqrt2-1)\varepsilon>1$. As $n\to\infty$ and $\varepsilon\to0$, $\tau'\to\tau$ in norm.
\end{proof}

\subsection{IC-CAM: a single field shared by all parties}\label{sec:qftic}
Suppose finally that three parties measure the \emph{same} field of mass $m$ in mutually spacelike separated regions,
\begin{equation}\label{eq:singlefield}
\M_A=\A_m(\mathcal O_A),\qquad \M_B=\A_m(\mathcal O_B),\qquad \M_C=\A_m(\mathcal O_C)\qquad\text{on }\mathcal H_m .
\end{equation}
The algebras commute, as an \emph{IC-CAM} configuration requires, but no tensor product of source spaces is given, so the SS-CAM and FCP-CAM are not available. Moreover, the factorization \eqref{eq:ACfactor} is a condition on the state, which we do not assume for the vacuum. The mass gap replaces it by an approximate factorization.

\begin{proposition}\label{prop:singlefield}
Let $\delta_{AC}\ge0$ be the supremum of all $\delta\ge0$ such that $\mathcal O_A+t\mathbf e_0$ is spacelike separated from $\mathcal O_C$ for $|t|<\delta$, and define $\delta_B$ in the same way for $\mathcal O_A\cup\mathcal O_C$ and $\mathcal O_B$. For the configuration \eqref{eq:singlefield} and the bilocal functional \eqref{eq:bilocal}, the vacuum satisfies
\[
1\le\Sc^*_{\omega_{\Omega_m}}\le1+2\big(e^{-m\delta_{AC}}+e^{-m\delta_B}\big)^{1/2}.
\]
\end{proposition}

\begin{proof}
Write $\omega=\omega_{\Omega_m}$, $f_X=\omega(F_X)$ and $g_X=\omega(G_X)$ for $X\in\{A,C\}$. Let $\delta<\delta_B$ and apply Lemma~\ref{lem:cluster} with $K=\delta H_m$ to $F_AF_C$ and $B_0$. Letting $\delta\uparrow\delta_B$, we obtain $|\omega(F_AB_0F_C)|\le|\omega(F_AF_C)|+e^{-m\delta_B}$. In the same way $|\omega(F_AF_C)|\le|f_Af_C|+e^{-m\delta_{AC}}$. The same estimates hold for $G$. Put $\eta=e^{-m\delta_{AC}}+e^{-m\delta_B}$. Since $\sqrt{x+y}\le\sqrt x+\sqrt y$,
\[
\Sc_\omega\le\sqrt{|f_Af_C|}+\sqrt{|g_Ag_C|}+2\sqrt\eta\le\sqrt{(|f_A|+|g_A|)(|f_C|+|g_C|)}+2\sqrt\eta\le1+2\sqrt\eta .
\]
The last step uses $|f_X|+|g_X|=\max_x|\omega(X_x)|\le1$.
\end{proof}

The bound is informative when it is below the general bound $\sqrt2$ of Theorem~\ref{thm:chain}(i), that is, for sufficiently large $m\delta_{AC}$ and $m\delta_B$.

\begin{table}[ht]
\centering\small
\begin{tabularx}{\textwidth}{>{\raggedright\arraybackslash}p{0.17\textwidth}>{\raggedright\arraybackslash}p{0.30\textwidth}X}
\toprule
Model & Field-theoretic realization & Values of $\Sc^*$\\
\midrule
Standard FCP-CAM & Independent fields, complementary wedges & $\sqrt2$ on all normal $S$-compatible states; range $[\sqrt2,2^{1-1/h}]$ on all normal states for $h\ge3$ (Theorems~\ref{thm:qft}, \ref{thm:qftgraph})\\
SS-CAM, star, vacuum & Independent fields, regions at distances $\delta_i$ & at most $\sqrt{1+e^{-2\min_i m_i\delta_i/h}}$ (Theorem~\ref{thm:vacuum})\\
SS-CAM, star, $\mathcal{SP}$ & $r$ sources with complementary wedges, the others with strictly separated double cones & range $[2^{r/(2h)},\sqrt2]$ (Theorem~\ref{thm:geometry}); violation generic (Theorem~\ref{thm:generic})\\
IC-CAM algebras, three parties & One field, three separated regions, vacuum & at most $1+2(e^{-m\delta_{AC}}+e^{-m\delta_B})^{1/2}$ (Proposition~\ref{prop:singlefield})\\
\bottomrule
\end{tabularx}
\caption{Free-field realizations of the three network models.}\label{tab:qft}
\end{table}

\section{Conclusions and discussion}\label{sec:concl}
The extension of maximal Bell violation to a network depends on three logically separate choices: the represented party algebras, the class of states, and the available measurements. The IC-CAM, SS-CAM, and FCP-CAM make successive layers of algebraic information explicit. The IC-CAM suffices for the universal bounds, including the correlation bound of Theorem~\ref{thm:corr}. The SS-CAM gives sourcewise and blockwise necessary conditions. The equivalences with strong stability are proved in the standard FCP-CAM.

The two-source all-normal-state criterion and the star source-product criterion have different state quantifiers. For a general graph, the aggregate equivalence requires all normal support-block marginals; source-product marginals alone need not exhaust this class. The fully local placement condition is sufficient, and no general converse is established here.

The common measurement sequences converge for each fixed normal state. Exact attainment at a finite index and uniform convergence over the whole normal state space are not asserted. The free-field results are formulated in the vacuum representation. Interpreting the correlations as those of an independent-source network requires the corresponding source-product condition on the state.

In the analysis of value ranges in Subsection~\ref{sec:range}, the optimized value is H\"older continuous in the state, and its range over normal states is an interval. Classical selected parties lower the compatible bound in quantized steps $2^{(h-k)/(2h)}$. Network Bell operators converging weakly to multiples of the identity give uniform lower bounds. Above the threshold $2^{(h-1)/(2h)}$ they exclude abelian and type~I factor blocks, and at $\sqrt2$ they force strong stability of standard factor blocks.

For free fields, the passage from the FCP-CAM to the SS-CAM is the passage from complementary wedges to separated regions. It changes neither the type nor the strong stability of the leaf algebras, but it changes the values of the functional. The product vacuum value of a star falls from $\sqrt2$ to at most $\sqrt{1+e^{-2\kappa/h}}$, and the lowest value over normal source-product states drops to $2^{r/(2h)}$, where $r$ is the number of sources with complementary wedges.


\begin{thebibliography}{99}
\bibitem{Bell} J.~S. Bell, ``On the Einstein Podolsky Rosen paradox,'' Physics Physique Fizika \textbf{1}, 195--200 (1964). \url{https://doi.org/10.1103/physicsphysiquefizika.1.195}.
\bibitem{CHSH} J.~F. Clauser, M.~A. Horne, A. Shimony, and R.~A. Holt, ``Proposed Experiment to Test Local Hidden-Variable Theories,'' Phys. Rev. Lett. \textbf{23}, 880--884 (1969). \url{https://doi.org/10.1103/physrevlett.23.880}.
\bibitem{HK} R. Haag and D. Kastler, ``An Algebraic Approach to Quantum Field Theory,'' J. Math. Phys. \textbf{5}, 848--861 (1964). \url{https://doi.org/10.1063/1.1704187}.
\bibitem{Kadison} R.~V. Kadison, ``Remarks on the Type of Von Neumann Algebras of Local Observables in Quantum Field Theory,'' J. Math. Phys. \textbf{4}, 1511--1516 (1963). \url{https://doi.org/10.1063/1.1703932}.
\bibitem{Araki1} H. Araki, ``A Lattice of Von Neumann Algebras Associated with the Quantum Theory of a Free Bose Field,'' J. Math. Phys. \textbf{4}, 1343--1362 (1963). \url{https://doi.org/10.1063/1.1703912}.
\bibitem{Araki2} H. Araki, ``Von Neumann Algebras of Local Observables for Free Scalar Field,'' J. Math. Phys. \textbf{5}, 1--13 (1964). \url{https://doi.org/10.1063/1.1704063}.
\bibitem{SW1} S.~J. Summers and R. Werner, ``Bell's inequalities and quantum field theory. I. General setting,'' J. Math. Phys. \textbf{28}, 2440--2447 (1987). \url{https://doi.org/10.1063/1.527733}.
\bibitem{SW2} S.~J. Summers and R. Werner, ``Bell's inequalities and quantum field theory. II. Bell's inequalities are maximally violated in the vacuum,'' J. Math. Phys. \textbf{28}, 2448--2456 (1987). \url{https://doi.org/10.1063/1.527734}.
\bibitem{SW3} S.~J. Summers and R. Werner, ``Maximal violation of Bell's inequalities is generic in quantum field theory,'' Commun. Math. Phys. \textbf{110}, 247--259 (1987). \url{https://doi.org/10.1007/bf01207366}.
\bibitem{HeMermin} K. He, J. Hou, S. Yang, and B. Zheng, ``Maximal Violation of Mermin Inequality for Commuting von Neumann Algebras and Multipartite Vacuum Entanglement in QFT,'' arXiv:2611.13981 (2026), preprint. \url{https://doi.org/10.48550/arXiv.2611.13981}.
\bibitem{BGP} C. Branciard, N. Gisin, and S. Pironio, ``Characterizing the Nonlocal Correlations Created via Entanglement Swapping,'' Phys. Rev. Lett. \textbf{104}, 170401 (2010). \url{https://doi.org/10.1103/physrevlett.104.170401}.
\bibitem{BRGP} C. Branciard, D. Rosset, N. Gisin, and S. Pironio, ``Bilocal versus nonbilocal correlations in entanglement-swapping experiments,'' Phys. Rev. A \textbf{85}, 032119 (2012). \url{https://doi.org/10.1103/physreva.85.032119}.
\bibitem{TSCA} A. Tavakoli, P. Skrzypczyk, D. Cavalcanti, and A. Ac\'in, ``Nonlocal correlations in the star-network configuration,'' Phys. Rev. A \textbf{90}, 062109 (2014). \url{https://doi.org/10.1103/physreva.90.062109}.
\bibitem{TPLR} A. Tavakoli, A. Pozas-Kerstjens, M.-X. Luo, and M.-O. Renou, ``Bell nonlocality in networks,'' Rep. Prog. Phys. \textbf{85}, 056001 (2022). \url{https://doi.org/10.1088/1361-6633/ac41bb}.
\bibitem{Renou} M.-O. Renou, E. B\"aumer, S. Boreiri, N. Brunner, N. Gisin, and S. Beigi, ``Genuine Quantum Nonlocality in the Triangle Network,'' Phys. Rev. Lett. \textbf{123}, 140401 (2019). \url{https://doi.org/10.1103/physrevlett.123.140401}.
\bibitem{LG} L.~T. Ligthart and D. Gross, ``The inflation hierarchy and the polarization hierarchy are complete for the quantum bilocal scenario,'' J. Math. Phys. \textbf{64}, 072201 (2023). \url{https://doi.org/10.1063/5.0143792}.
\bibitem{RXL} M.-O. Renou, X. Xu, and L.~T. Ligthart, ``Two convergent NPA-like hierarchies for the quantum bilocal scenario,'' J. Math. Phys. \textbf{67}, 012203 (2026). \url{https://doi.org/10.1063/5.0211008}.
\bibitem{ZYHH} B. Zheng, S. Yang, J. Hou, and K. He, ``Violation of Bell-type Inequalities on Mutually-commuting von Neumann Algebra Models of Entanglement Swapping Networks,'' arXiv:2603.01466v5 [math.FA] (2026). \url{https://arxiv.org/abs/2603.01466v5}.
\bibitem{YHH} S. Yang, J. Hou, and K. He, ``Quantum Network Nonlocality and Algebraic Structure of Independent Parties in Mutually-Commuting von Neumann Algebra Models,'' arXiv:2604.17765v1 (2026), preprint. \url{https://doi.org/10.48550/arXiv.2604.17765}.
\bibitem{BW1} J.~J. Bisognano and E.~H. Wichmann, ``On the duality condition for a Hermitian scalar field,'' J. Math. Phys. \textbf{16}, 985--1007 (1975). \url{https://doi.org/10.1063/1.522605}.
\bibitem{BW2} J.~J. Bisognano and E.~H. Wichmann, ``On the duality condition for quantum fields,'' J. Math. Phys. \textbf{17}, 303--321 (1976). \url{https://doi.org/10.1063/1.522898}.
\bibitem{FS} M. Florig and S.~J. Summers, ``On the statistical independence of algebras of observables,'' J. Math. Phys. \textbf{38}, 1318--1328 (1997). \url{https://doi.org/10.1063/1.531812}.
\bibitem{HJ} J. Hamhalter and S. Jin, ``Operational independence and tensor products of C*-algebras,'' J. Math. Phys. \textbf{58}, 032303 (2017). \url{https://doi.org/10.1063/1.4978869}.
\bibitem{Fine} A. Fine, ``Joint distributions, quantum correlations, and commuting observables,'' J. Math. Phys. \textbf{23}, 1306--1310 (1982). \url{https://doi.org/10.1063/1.525514}.
\bibitem{JNPPSW} M. Junge, M. Navascu\'es, C. Palazuelos, D. P\'erez-Garc\'ia, V.~B. Scholz, and R.~F. Werner, ``Connes' embedding problem and Tsirelson's problem,'' J. Math. Phys. \textbf{52}, 012102 (2011). \url{https://doi.org/10.1063/1.3514538}.
\bibitem{Ozawa} N. Ozawa, ``Tsirelson's problem and asymptotically commuting unitary matrices,'' J. Math. Phys. \textbf{54}, 032202 (2013). \url{https://doi.org/10.1063/1.4795391}.
\bibitem{Kuramochi} Y. Kuramochi, ``Quantum incompatibility of channels with general outcome operator algebras,'' J. Math. Phys. \textbf{59}, 042203 (2018). \url{https://doi.org/10.1063/1.5008300}.
\bibitem{Tsirelson} B.~S. Cirel'son, ``Quantum generalizations of Bell's inequality,'' Lett. Math. Phys. \textbf{4}, 93--100 (1980). \url{https://doi.org/10.1007/bf00417500}.
\bibitem{HC} H. Halvorson and R. Clifton, ``Generic Bell correlation between arbitrary local algebras in quantum field theory,'' J. Math. Phys. \textbf{41}, 1711--1717 (2000). \url{https://doi.org/10.1063/1.533253}.
\bibitem{Haagerup} U. Haagerup, ``The standard form of von Neumann algebras,'' Math. Scand. \textbf{37}, 271--283 (1975). \url{https://doi.org/10.7146/math.scand.a-11606}.
\bibitem{VH} M. Vuji\v{c}i\'c and F. Herbut, ``A quantum-mechanical theory of distant correlations,'' J. Math. Phys. \textbf{25}, 2253--2259 (1984). \url{https://doi.org/10.1063/1.526418}.
\bibitem{Huang} S. Huang, ``Dense coding and quantum teleportation using type II$_1$ von Neumann algebras,'' J. Math. Phys. \textbf{60}, 082107 (2019). \url{https://doi.org/10.1063/1.5031165}.
\bibitem{Powers} R.~T. Powers, ``Representations of uniformly hyperfinite algebras and their associated von Neumann rings,'' Ann. of Math. \textbf{86}, 138--171 (1967). \url{https://doi.org/10.2307/1970364}.
\bibitem{ArakiWoods} H. Araki and E.~J. Woods, ``A classification of factors,'' Publ. Res. Inst. Math. Sci. \textbf{4}, 51--130 (1968). \url{https://doi.org/10.2977/prims/1195195263}.
\bibitem{McDuff} D. McDuff, ``Central sequences and the hyperfinite factor,'' Proc. London Math. Soc. (3) \textbf{21}, 443--461 (1970). \url{https://doi.org/10.1112/plms/s3-21.3.443}.
\bibitem{BDF} D. Buchholz, C. D'Antoni, and K. Fredenhagen, ``The universal structure of local algebras,'' Commun. Math. Phys. \textbf{111}, 123--135 (1987).
\bibitem{Buchholz} D. Buchholz, ``Product states for local algebras,'' Commun. Math. Phys. \textbf{36}, 287--304 (1974).
\bibitem{DL} C. D'Antoni and R. Longo, ``Interpolation by type I factors and the flip automorphism,'' J. Funct. Anal. \textbf{51}, 361--371 (1983).
\bibitem{Fredenhagen} K. Fredenhagen, ``A remark on the cluster theorem,'' Commun. Math. Phys. \textbf{97}, 461--463 (1985).
\end{thebibliography}
\end{document}